\PassOptionsToPackage{table}{xcolor}
\documentclass[sigconf,nonacm,balance=false]{acmart}
\setcopyright{none}

\AtBeginDocument{%
  }

\usepackage{fvextra}

\usepackage{listings}

\lstdefinestyle{tidalcode}{
  basicstyle=\ttfamily\footnotesize,
  breaklines=true,
  columns=fullflexible,
  keepspaces=true,
  showstringspaces=false,
  frame=single
}

\DefineVerbatimEnvironment{Prompt}{Verbatim}{
  fontsize=\footnotesize, baselinestretch=0.95,
  breaklines=true,
  breakanywhere=true,
  frame=single,
  framesep=2mm
}

\usepackage{amsmath}
\usepackage{mathtools}
\usepackage{graphicx}
\usepackage[ruled, vlined, linesnumbered]{algorithm2e}
\usepackage{makecell}
\usepackage{xcolor}
\usepackage{booktabs}  
\usepackage{multirow}  
\usepackage{caption}   
\usepackage{enumitem}
\usepackage{tikz}
\usepackage[most]{tcolorbox}
\tcbuselibrary{listings, breakable, skins}
\usepackage{marginnote}

\tcbset{
  ragstyle/.style={
    colback=white,
    colframe=black,
    boxrule=0.8pt,
    toprule=1.5pt,
    bottomrule=1.5pt,
    arc=0mm,
    left=2mm,
    right=2mm,
    top=2mm,
    bottom=2mm,
    width=\textwidth,
    enlarge left by=0mm,
    before skip=1em,
    after skip=1em
  }
}

\newcommand{\circledchar}[2][gray!100]{%
  \tikz[baseline=(char.base)]{%
    \node[shape=circle,draw=#1,fill=#1,text=white,inner sep=0.75pt,scale=0.85] (char) {#2};%
  }%
}

\definecolor{reviewcolormeta}{HTML}{4C58B8}
\definecolor{reviewcolorone}{HTML}{24858A}
\definecolor{reviewcolorfour}{HTML}{8D479B}
\definecolor{reviewcolorfive}{HTML}{A46A33}
\colorlet{reviewcolor}{reviewcolorfive}
\newcommand{\reviewselectcolor}[1]{%
  \IfBeginWith{#1}{R1.}{\colorlet{reviewcolor}{reviewcolorone}}{%
    \IfBeginWith{#1}{R4.}{\colorlet{reviewcolor}{reviewcolorfour}}{%
      \IfBeginWith{#1}{R5.}{\colorlet{reviewcolor}{reviewcolorfive}}{%
        \colorlet{reviewcolor}{reviewcolormeta}%
      }%
    }%
  }%
}
\newlength{\reviewcenterx}
\newlength{\reviewmargin}
\tikzset{reviewlabel/.style={
  draw=reviewcolor, fill=reviewcolor!10,
  rounded corners=3pt, line width=0.6pt,
  inner xsep=4pt, inner ysep=2pt,
  text=black, font=\normalfont\footnotesize
}}

\newcommand{\rmeta}[2][0pt]{%
  \begingroup
  \tikz[remember picture,overlay]{%
    \coordinate (reviewtext) at (0,0);
    \pgfextractx{\reviewcenterx}
      {\pgfpointanchor{current page}{center}}%
    \setlength{\reviewmargin}{1in}%
    \addtolength{\reviewmargin}{\hoffset}%
    \addtolength{\reviewmargin}{\oddsidemargin}%
    \foreach \reviewitem [count=\reviewindex from 0] in {#2} {%
      \reviewselectcolor{\reviewitem}%
    \ifdim\reviewcenterx>0pt
      \addtolength{\reviewmargin}{-\marginparsep}%
      \coordinate (reviewedge) at
        ([xshift=\reviewmargin]current page.west);
      \node[reviewlabel,anchor=east,yshift={6pt+#1+14pt*\reviewindex}]
        (reviewbox) at (reviewedge |- reviewtext) {\reviewitem};
      \draw[reviewcolor,line width=0.7pt]
        (reviewbox.east) -- ++(0.5\marginparsep,0)
        |- ([yshift=-2pt]reviewtext);
    \else
      \addtolength{\reviewmargin}{\textwidth}%
      \addtolength{\reviewmargin}{\marginparsep}%
      \coordinate (reviewedge) at
        ([xshift=\reviewmargin]current page.west);
      \node[reviewlabel,anchor=west,yshift={6pt+#1+14pt*\reviewindex}]
        (reviewbox) at (reviewedge |- reviewtext) {\reviewitem};
      \draw[reviewcolor,line width=0.7pt]
        (reviewbox.west) -- ++(-0.5\marginparsep,0)
        |- ([yshift=-2pt]reviewtext);
    \fi
    }%
  }%
  \endgroup
}

\providecommand{\rmeta}[1]{}
\renewcommand{\rmeta}[1]{}
\colorlet{reviewcolorone}{black}
\colorlet{reviewcolortwo}{black}
\colorlet{reviewcolorthree}{black}
\colorlet{reviewcolorfour}{black}
\colorlet{reviewcolorfive}{black}
\colorlet{reviewcolorsix}{black}

\newcommand{\runex}[1]{\par\noindent$\triangleright$\,\textbf{#1.}}

\newcommand{\contribution}[2]{%
  \par\smallskip
  \begingroup
  \emergencystretch=1em
  \textbullet\hspace{0.25em}\textbf{#1} #2\par
  \endgroup
}

\makeatletter
\providecommand{\tcp}{\@ifstar{\@tcpstar}{\@tcpno}}
\newcommand{\@tcpstar}[1]{\hfill \texttt{//} #1} 
\newcommand{\@tcpno}[1]{\texttt{//} #1}          
\makeatother

\newtheoremstyle{acmproblem}%
  {.5\baselineskip plus .2\baselineskip minus .2\baselineskip}
  {.5\baselineskip plus .2\baselineskip minus .2\baselineskip}
  {\normalfont}
  {\parindent}
  {\bfseries}
  {.}
  {.5em}
  {\thmname{#1}\thmnote{ \normalfont(#3)}}
\theoremstyle{acmproblem}
\newtheorem*{problemdefinition}{Problem Definition}
\theoremstyle{acmplain}

\begin{document}
\newcommand{\sysname}{\textsf{TIDAL}}
\newcommand{\sysfull}{Task-Intent-Driven Adaptive Linking}

\title[TIDAL: Multi-Dataset Retrieval in Data Lakes]{TIDAL: Query-Adaptive Edge Reweighting for Multi-Dataset Retrieval in Data Lakes}

\author{Zhengcheng Liu}
\affiliation{%
  \institution{The Chinese University of Hong Kong, Shenzhen}
  \city{Shenzhen}
  \country{China}}
\email{zhengchengliu@link.cuhk.edu.cn}

\author{Yue Zhang}
\affiliation{%
  \institution{The Chinese University of Hong Kong, Shenzhen}
  \city{Shenzhen}
  \country{China}}
\email{223040247@link.cuhk.edu.cn}

\author{Yingli Zhou}
\affiliation{%
  \institution{The Chinese University of Hong Kong, Shenzhen}
  \city{Shenzhen}
  \country{China}}
\email{yinglizhou@link.cuhk.edu.cn}

\author{Chenhao Ma}
\authornote{Corresponding author.}
\affiliation{%
  \institution{The Chinese University of Hong Kong, Shenzhen}
  \city{Shenzhen}
  \country{China}}
\email{machenhao@cuhk.edu.cn}

\renewcommand{\shortauthors}{Liu et al.}

\begin{abstract}
  The rapid growth of heterogeneous data lakes has made identifying a task-relevant set of datasets for downstream analytical tasks an important data management challenge. Existing dataset search methods primarily rely on keyword matching or embedding similarity, treating datasets as independent objects and overlooking their logical dependencies. Recent structure-aware approaches exploit dataset hierarchies or graph-based connections, but their generic, static structures neither capture data-lake-specific operational and contextual relations nor adapt graph traversal to query intent. Consequently, they may miss complementary datasets or drift into irrelevant neighborhoods during multi-hop retrieval.
  
  To address these limitations, we present \textbf{\sysname} (\sysfull), a query-adaptive framework for multi-dataset retrieval in heterogeneous data lakes. \sysname\ constructs a data-discovery-oriented graph index that represents datasets using hierarchy-enriched metadata and connects them through typed operational and contextual relations. It further introduces Query-Adaptive Edge Reweighting (QAER) to assign query-dependent relevance weights to individual typed edges using their relation types and edge-specific rationales. Starting from initially relevant datasets, \sysname\ performs query-guided graph expansion to discover complementary datasets and uses both dataset semantics and retrieval provenance to produce a task-relevant final result. Across five data lake benchmarks, \sysname\ achieves the best F1 and Exact Match results, with relative F1 gains of 8.6--47.7\% over the strongest competing baseline on each benchmark.
\end{abstract}

\maketitle

\section{Introduction}
\label{sec:intro}

\begin{figure}[t]
    \centering
    \includegraphics[width=\linewidth]{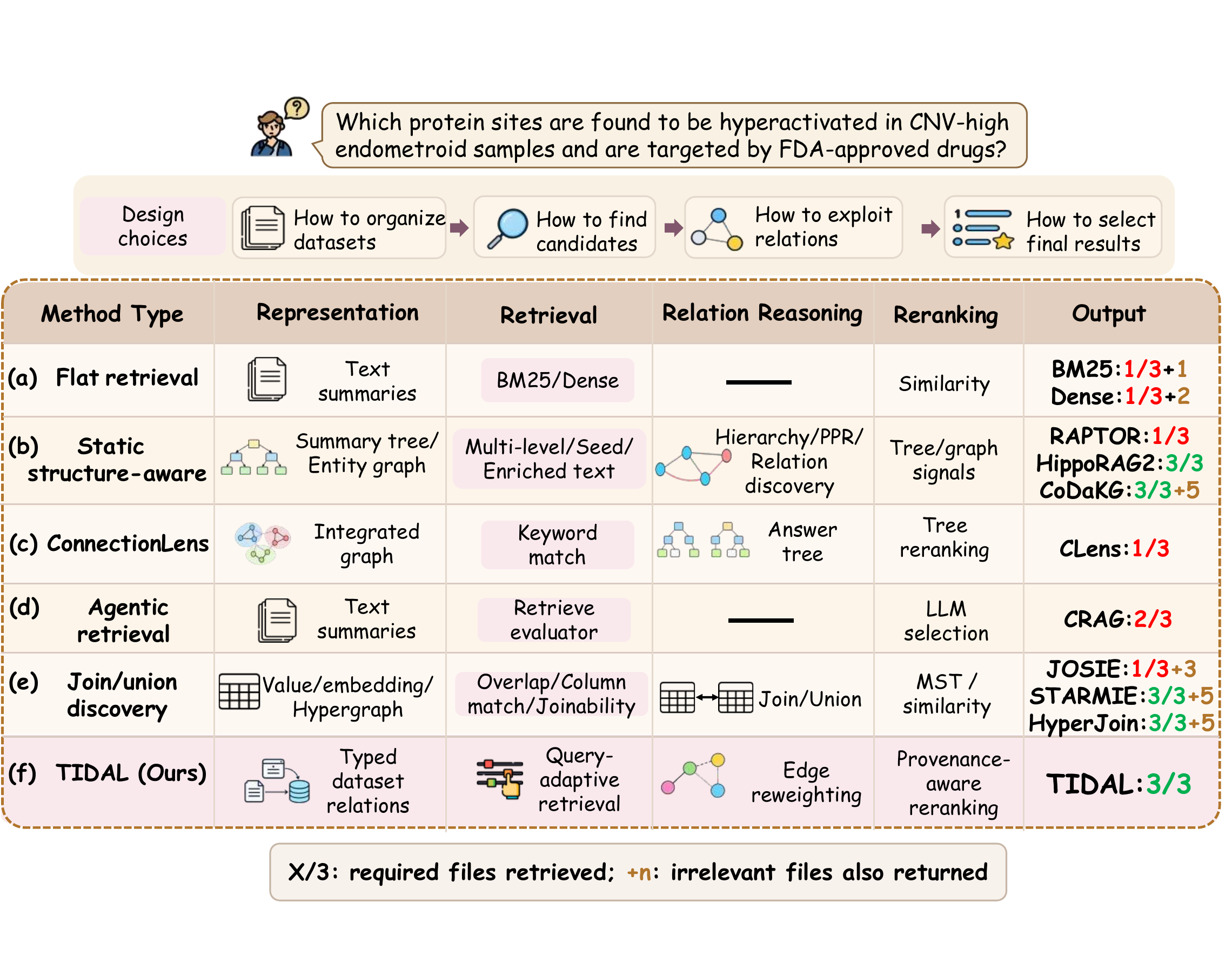}
    \caption{Simplified workflows of representative methods and their actual outputs for the example query.}%
    \label{fig:teaser1}
\end{figure}

With the rapid growth of modern enterprise data lakes, data scientists and analysts face an increasingly severe bottleneck: \textit{data discovery}. Data scientists reportedly spend a substantial portion of their time preparing data rather than analyzing it and interpreting the results~\cite{Patondatadiscovery}. As repositories grow to thousands of heterogeneous files, ranging from tabular datasets to semi-structured and unstructured data~\cite{lai2025KramaBench}, identifying all datasets needed for a specific analytical task becomes increasingly difficult. This paper studies a formulation of data discovery: \textit{query-driven multi-dataset retrieval}. Given a complex analytical query (e.g., the biomedical query in Figure~\ref{fig:teaser1}), a user rarely needs a single file. The goal is to retrieve a \emph{task-relevant} set of datasets that includes all files needed for the analysis and excludes irrelevant ones. In this example, the analysis requires clinical metadata, protein-activation records, and drug-target tables.

Most dataset search systems rely on keyword matching or dense representations of textual metadata, thereby treating files as independent retrieval units. More recently, Large Language Models (LLMs) have emerged as powerful natural language interfaces for data interaction, motivating various LLM-based data search systems~\cite{wei2025revisiting,2025Pneuma,russo2025deepresearchnewanalytics}. Structure-aware methods such as RAPTOR~\cite{sarthi2024raptor}, HippoRAG2~\cite{gutierrez2025ragmemorynonparametriccontinual}, CoDaKG~\cite{shi2026CBDKG}, and ConnectionLens~\cite{anadiotis2022graph,chanial2018connectionlens} organize files into trees or graphs; CRAG~\cite{yan2024correctiveretrievalaugmentedgeneration} adapts retrieval through corrective actions; and table-discovery methods such as JOSIE~\cite{zhu2019josie}, STARMIE~\cite{fan2023semantics}, and HyperJoin~\cite{liu2026hyperjoin} search for joinable or unionable tables. Figure~\ref{fig:teaser1} compares these methods across four design choices: how they organize datasets, find candidates, exploit relations, and select final results.

{\bf Challenge.} The central challenge in multi-dataset retrieval, however, is not merely to retrieve better initial candidates or construct a richer graph. It is to determine {\em which valid cross-file relations are useful for the current analytical task}. The retrieval utility of a relation is query-dependent: a connection that is essential for one query may be distracting for another, even though the underlying graph is unchanged.

On the example query in Figure~\ref{fig:teaser1}, which requires three files, BM25, dense retrieval, and RAPTOR each find only one, whereas CoDaKG finds all three but also returns five irrelevant files (see Figure~\ref{fig:case-biomedical} for details). HippoRAG2 retrieves the exact set here, but reaches an exact match on only 29.95\% of KramaBench queries (Table~\ref{tab:main_results}). We attribute such failures to three limitations.

\circledchar{1}\hspace{0.45em}\textbf{Dataset isolation in flat retrieval.} Flat retrievers such as BM25 and dense embedding models score each file independently against the query. They cannot exploit how datasets are organized or connected and may therefore miss essential supporting files, such as lookup tables or metadata files, that have little direct overlap with the query.

\circledchar{2}\hspace{0.45em}\textbf{Relation semantics insufficient for analytical workflows.} Existing structures primarily capture topical or entity associations, or generic relations based on schemas, data overlap, and metadata. Although useful, these signals do not explicitly represent the operational and contextual roles through which heterogeneous files work together, such as whether one file can be joined with another, decodes its values, explains its schema, or provides spatial context. As a result, they may retrieve individually relevant files without recovering the full set of datasets required for the task.

\circledchar{3}\hspace{0.45em}\textbf{Topological noise from query-independent relation signals.} Even a structurally valid relation is not necessarily useful for the current query. Existing graph retrievers typically rely on fixed transition weights or aggregate graph signals for ranking, while workflow-level correction does not determine which individual edges should guide expansion. Applying the same relational importance across queries can therefore follow valid but task-irrelevant paths, introducing topological noise and semantic drift.

{\bf Our solution.} To address limitations \circledchar{1}, \circledchar{2}, and \circledchar{3}, we propose \textbf{\sysname} (\sysfull), a query-adaptive graph retrieval framework for heterogeneous data lakes that formulates multi-dataset retrieval as query-conditioned relational reasoning.

In the offline phase, \sysname\ addresses \circledchar{1} and \circledchar{2} by constructing a data-discovery-oriented graph index. Each dataset is represented by its path, schema, and LLM-generated summary and connected to other datasets through typed relations with file-pair-specific rationales. For example, operational edges such as semantic joins identify datasets that can be integrated, whereas contextual edges such as dictionary lookups and metadata links decode coded values and provide schema, provenance, or organizational information. In the online phase, \sysname\ first retrieves directly relevant seed datasets using dense embeddings. To address \circledchar{3}, Query-Adaptive Edge Reweighting (QAER) operationalizes query-conditioned relational relevance by comparing the query with each edge's type-and-rationale description. The resulting edge-specific weights define a query-conditioned transition matrix. Personalized PageRank over the reweighted graph then expands from the seeds to discover complementary datasets while avoiding task-irrelevant paths. Finally, a provenance-aware LLM reranker uses dataset semantics and traversal evidence to filter residual noise and select a task-relevant set of datasets.

In summary, this paper makes the following contributions:
\contribution{Task-oriented graph indexing for multi-dataset retrieval:}{We construct an index that combines hierarchy-enriched dataset representations with typed, rationale-annotated edges that capture operational relations, such as semantic joins, and contextual relations, such as dictionary lookups and metadata links.}

\contribution{Query-adaptive graph traversal:}{We introduce QAER, an efficient edge reweighting mechanism that operationalizes query-conditioned relational relevance by dynamically weighting individual edges according to the query, their relation types, and their file-pair-specific rationales.}

\contribution{Provenance-aware LLM reranking:}{We generate traversal evidence for expanded candidates and use it to guide final LLM selection, improving precision while retaining the recall benefits of multi-hop graph expansion.}

\contribution{Comprehensive evaluation:}{We evaluate \sysname\ on five benchmarks: KramaBench~\cite{lai2025KramaBench}, BIRD-Adapted~\cite{li2024can}, ACORDAR-Derived~\cite{chen2024acordar2}, SANTOS-Adapted~\cite{santos}, and WikiJoin-Adapted~\cite{lakebench}. \sysname\ achieves the best F1 and Exact Match results on all five (Table~\ref{tab:main_results}), with relative F1 gains of 8.6--47.7\% over the strongest competing baseline on each benchmark.}

\textbf{Organization.} The remainder of this paper is structured as follows. Section~\ref{sec:related_work} surveys related work, and Section~\ref{sec:preliminaries} defines the problem setting and retrieval task. Section~\ref{sec:architecture} presents the system overview, while Sections~\ref{sec:offline} and~\ref{sec:online} detail the offline and online phases, respectively. Section~\ref{sec:experiments} reports the experimental results and ablation studies. Finally, Section~\ref{sec:conclusion} concludes the paper.

\begin{figure*}[t]
  \centering
   \includegraphics[width=\textwidth]{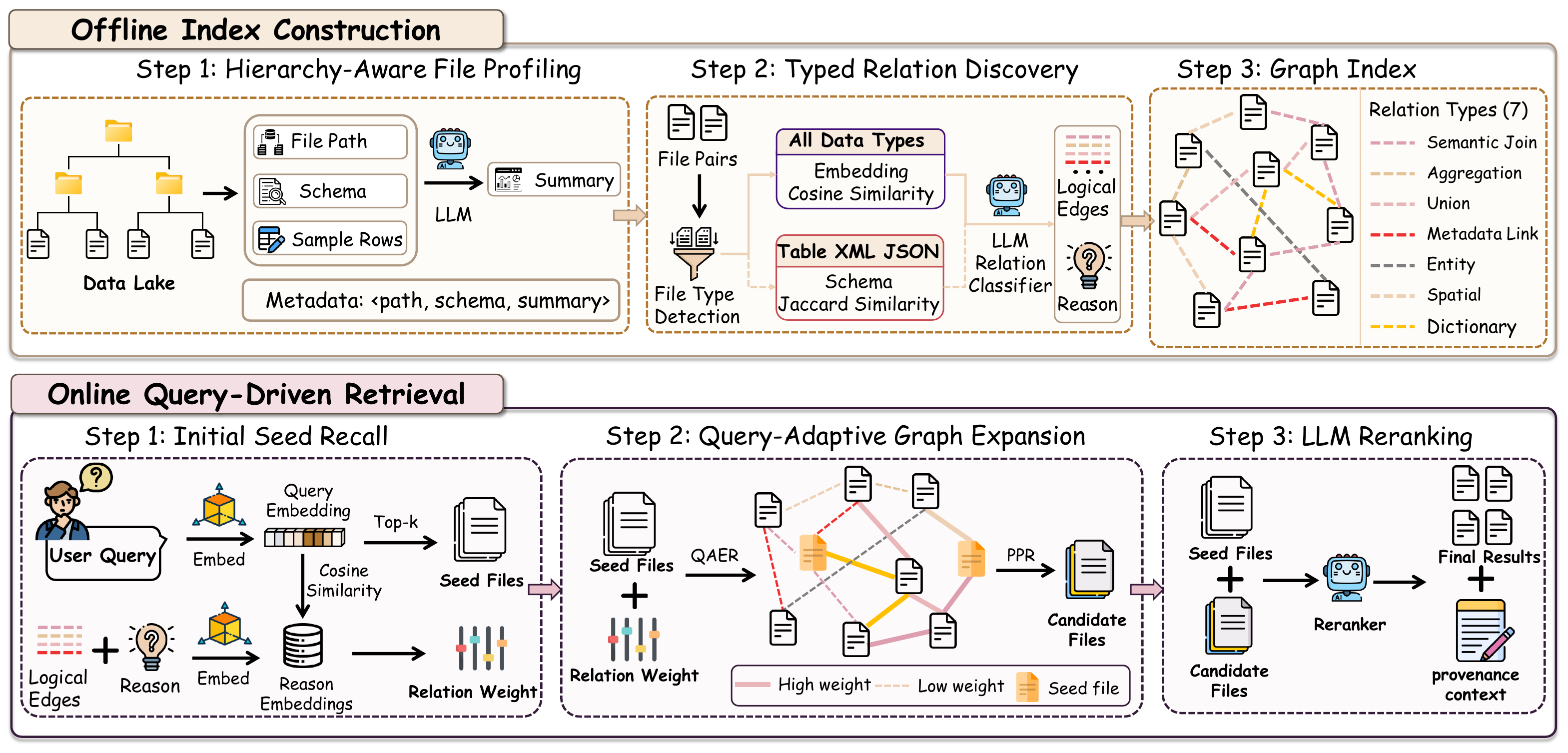}

  \caption{Overview of \sysname. The offline phase builds a typed graph
  index from file profiles; the online phase combines seed recall,
  QAER-guided PPR expansion, and provenance-aware reranking.}
  \label{fig:architecture}
\end{figure*}

\section{Related Work}
\label{sec:related_work}

\subsection{Query-Oriented Dataset Search}
Dataset search aims to identify datasets that satisfy a user-specified
information need~\cite{Chapman_2019,Hulsebos2024datasetsearch}. Early
web-scale systems, such as Google Dataset Search~\cite{brickley2019google},
primarily indexed publisher-provided metadata. Classical sparse retrievers,
represented by BM25~\cite{robertson2009probabilistic}, rank datasets through
lexical overlap, whereas dense retrievers encode queries and dataset
descriptions into a shared semantic space~\cite{karpukhin2020dense}. Recent
systems such as PNEUMA~\cite{2025Pneuma} and LEDD~\cite{LEDD2025} use LLMs to
improve dataset representations and natural-language access, while broader
systems such as Data Civilizer~\cite{dong2020datacivilizer2} integrate data
discovery with preparation and analytics workflows. These methods improve
query--dataset matching, but generally rank each dataset independently.

Another line of work formulates discovery around a downstream task. METAM
~\cite{galhotra2023metamgoalorienteddatadiscovery} and Mileena
~\cite{huang2023fastprivatetaskbaseddataset} search for data that improves a
computable ML task, while KATS~\cite{wei2025revisiting} derives analytical tasks from scientific literature. In contrast, our input is a natural-language analytical query, and the desired output is a variable-size set of complementary datasets. 

\subsection{Structure-Aware and Adaptive Retrieval}
\textbf{Generic retrieval.}
Structure-aware RAG organizes retrieval units into hierarchical or graph
indices. RAPTOR~\cite{sarthi2024raptor}, the tree-based baseline in our
evaluation, recursively clusters and summarizes text to retrieve at multiple
levels of abstraction. Graph-based methods connect entities or passages for
multi-hop propagation~\cite{edge2025localglobalgraphrag}; HippoRAG2
~\cite{gutierrez2025ragmemorynonparametriccontinual}, one of our graph-based
baseline, combines a knowledge graph with Personalized PageRank
(PPR)~\cite{HaveliwalaPPR} and passage integration. These generic structures
capture topical or entity associations rather than the functional roles of
datasets in an analytical workflow. Multi-stage pipelines can further refine
first-stage candidates through learned or generative reranking
~\cite{glass2022re2g,zhang2025erarag}. Adaptive-RAG
~\cite{jeong-etal-2024-adaptiverag}, CRAG
~\cite{yan2024correctiveretrievalaugmentedgeneration}, and Self-RAG
~\cite{asai2023selfraglearningretrievegenerate} further adapt retrieval
routing, correction, or generation. 

\textbf{Dataset-oriented graph retrieval.}
Aurum~\cite{fernandez2018aurum} targets structured enterprise tables. Its
hypergraph uses columns as primary nodes, weighted edges to represent schema
similarity and candidate primary-key/foreign-key links,
and hyperedges to capture table and source membership. These precomputed
relations support explicit discovery and join-path queries.
ConnectionLens~\cite{anadiotis2022graph,chanial2018connectionlens} integrates
heterogeneous data into a unified graph through structural links and entity
matching, and retrieves answer trees that connect query keywords. More recently,
CoDaKG~\cite{shi2026CBDKG} extends dataset graphs to heterogeneous file
formats. It represents datasets and catalog entities,
and derives generic schema- and data-overlap links from format-specific
content units, alongside metadata relations such as replicas, variants, and subsets. These graph signals are subsequently used for learned dataset reranking.

Like CoDaKG, \sysname\ operates over heterogeneous files, but organizes its
graph around how files work together in an analytical task. Each physical
file is a retrieval node, and directed edges distinguish operational and
contextual relations such as joins, dictionary lookups, metadata links, and
spatial references. More importantly, \sysname\ matches the query against
each edge's type-and-rationale description to produce edge-specific
transition weights for query-adaptive multi-hop traversal.

\subsection{Table Join and Union Search}
A complementary line of dataset discovery studies pairwise table
compatibility. JOSIE~\cite{zhu2019josie} searches for joinable tables through
value overlap. HyperJoin~\cite{liu2026hyperjoin} is a hypergraph-based
joinable-table retriever that learns column representations and applies
maximum-spanning-tree reranking. STARMIE~\cite{fan2023semantics},
LIFTus~\cite{Qiu2025LIFTus}, and TACTUS
~\cite{sun2026efficienteffectivetablecentrictable} learn column- or
table-level representations for table union search. GenTUS
~\cite{zhang2026generativeretrievaltableunion} instead formulates union
search as generative retrieval, and LakeBench~\cite{lakebench}
supports large-scale evaluation of join and union discovery. More broadly,
contextual table encoders such as TaBERT, TAPAS, and TURL
~\cite{yin2020tabertpretrainingjointunderstanding,Herzig_2020,deng2020turltableunderstandingrepresentation}
provide general-purpose representations for table understanding. These methods
optimize a specific form of pairwise tabular compatibility, whereas
\sysname\ retrieves a task-dependent set of heterogeneous, functionally
related data artifacts.

\section{Problem Setting and Formulation}
\label{sec:preliminaries}

Before presenting the architecture of \sysname, we define the problem
setting and the query-driven multi-dataset retrieval task.

We consider a heterogeneous data lake
$\mathcal{D}=\{d_1,d_2,\ldots,d_n\}$ comprising physical data files. Each file
$d_i$ is a retrieval unit and may differ in format, structure, and
available metadata. Files may also be organized into directories that
provide physical grouping information. We use \emph{file} to denote
the physical object and \emph{dataset} when referring to it as a
retrieval unit.

A natural-language analytical query $q$ describes a user's data need.
Unlike single-dataset search, satisfying such a query may require a
set of complementary datasets. {\color{reviewcolorfour}For example, investigating how extreme weather affected
wildfire severity across counties may require \rmeta{R4.O2}weather
observations, event-level wildfire records, evacuation
notices, geospatial county boundaries, and agency situation
reports. Some supporting files, such as county boundaries
or incident-code dictionaries, may have little direct
textual overlap with the query while remaining necessary
to align and interpret the evidence.}

Under this setting, we define the retrieval task as follows.

{\color{reviewcolorfour}
\begin{problemdefinition}[Query-Driven Multi-Dataset Retrieval]\rmeta{R4.O1}
Given a data lake $\mathcal{D}$ and a natural-language analytical
query $q$, each file $d\in\mathcal{D}$ has an unobserved graded
relevance $r_q(d)\in[0,1]$, the extent to which $d$ contributes to
answering $q$. A retrieval system $f_{\boldsymbol{\theta}}$ returns a
variable-size set
\begin{equation}
    S^* = f_{\boldsymbol{\theta}}(q,\mathcal{D}),
    \qquad S^* \subseteq \mathcal{D},
\end{equation}
that should contain the files sufficiently relevant to answer $q$ and
no others. Here, $\boldsymbol{\theta}$ denotes the system
configuration, such as similarity thresholds and retrieval cutoffs.
\end{problemdefinition}

Relevance $r_{q}$ is therefore a sliding scale, whereas returning a file is a
discrete decision. Because $r_q$ is unobserved, our evaluation fixes
this decision boundary through the annotated ground-truth set of each
query (Section~\ref{sec:experiments}).
}

\section{\sysname{} Overview}
\label{sec:architecture}

Existing methods either treat datasets independently, rely on generic structures that do not capture task-specific dataset relations, or traverse graphs without adapting to query intent. To address these limitations, we design \textbf{\sysname}, an end-to-end, query-adaptive graph retrieval framework. At its core, \sysname\ represents the data lake using a data-discovery-oriented graph index $\mathcal{G}$. Each node in $\mathcal{G}$ represents a physical data file using its hierarchical path, schema, and LLM-generated summary, while typed edges capture cross-file operational and contextual relations. As illustrated in Figure~\ref{fig:architecture}, the workflow of \sysname\ comprises two primary phases: \textit{offline index construction} and \textit{online query-driven retrieval}.

\subsection{Offline Phase: Index Construction}
As shown in the upper part of Figure~\ref{fig:architecture}, the
offline phase transforms {\color{reviewcolorfour}a raw data lake}\rmeta{R4.Q1} into the graph
index $\mathcal{G}$, which captures hierarchical context in its node
representations and cross-file logical dependencies in its typed
edges.

The system first enumerates the data files in the lake and records
their paths. Each resulting file node
is enriched with a metadata tuple
$\langle \text{path}, \text{schema}, \text{summary} \rangle$, where the
schema is extracted from the file and the summary is generated by an
LLM. Together, these attributes provide a hierarchy-aware semantic
representation of each file. Directory hierarchy is optional profiling context rather than a retrieval prerequisite: {\color{reviewcolorfive}without meaningful directories, \rmeta{R5.O3}\sysname\ constructs profiles from file identifiers, schemas, samples, and metadata. Our implementation currently reads a local file system but can be extended to object storage (e.g., Amazon S3).}

Based on these enriched file representations, the system constructs
the typed dataset graph $\mathcal{G}$. A dual-path coarse-recall
mechanism first identifies potentially related file pairs, after which
an LLM validates and classifies their logical relations according to
the predefined relation taxonomy $\mathcal{R}$. Each validated relation
is represented as a directed typed edge in $\mathcal{G}$ and is
annotated with an edge-specific rationale explaining the connection.
The relation type and rationale are jointly embedded for subsequent
query-adaptive edge weighting. The resulting graph index provides the
structural and semantic foundation for the online query-driven
retrieval phase.

\subsection{Online Phase: Query-Driven Retrieval}
As shown in the lower part of Figure~\ref{fig:architecture}, given a
natural-language query $q$ describing an analytical data need, the
online phase retrieves a set of file nodes $S^*$ that collectively
supports the analysis specified by $q$. The retrieval process consists
of three stages: embedding-based seed recall, query-adaptive multi-hop
expansion, and provenance-aware LLM reranking.

In the first stage, \sysname\ matches $q$ against the
hierarchy-enriched representations of the file nodes and retrieves an
initial seed set $S_{seed}$. These seed nodes capture the files that are
directly relevant to the query and provide the starting points for
subsequent graph expansion.

In the second stage, Query-Adaptive Edge Reweighting (QAER) assigns a
query-dependent relevance weight to each typed edge by matching the
query with its precomputed type-and-rationale embedding. Personalized
PageRank (PPR) then expands from
$S_{seed}$ over the reweighted graph to discover a set of complementary
file nodes $S_{exp}$. The seed and expanded sets are combined to form
the candidate pool $S_{pool} = S_{seed} \cup S_{exp}$.

In the third stage, a provenance-aware LLM reranker evaluates the
candidate pool using the metadata of each file node together with the
provenance context derived from the typed traversal paths of the
graph-expanded candidates. It filters irrelevant candidates and
selects the final file-node set $S^*$.



\section{Offline: Graph Index Construction}
\label{sec:offline}
This section formalizes and constructs the data-discovery-oriented graph
index $\mathcal{G}$ introduced in Section~\ref{sec:architecture}. We first
define the graph index and then detail its two main construction stages:
hierarchy-aware file profiling and typed relation discovery.

\runex{Running example}
We use the query ``How many marine beaches from 2002
to 2023 remained safe for swimming throughout the entire
period?'' to illustrate the indexing and retrieval stages.
Answering it requires all 22 annual water-quality files.

\begin{definition}[Data-Discovery-Oriented Graph Index $\mathcal{G}$]
The data lake is represented as a directed, edge-labeled graph
$\mathcal{G}=(\mathcal{V}_{file},\mathcal{E}_G,\mathcal{R})$, where
$\mathcal{V}_{file}$ contains one node for each physical data file,
$\mathcal{R}$ is the predefined relation taxonomy, and
$\mathcal{E}_G\subseteq
\mathcal{V}_{file}\times\mathcal{R}\times\mathcal{V}_{file}$. An edge
$(u,r,v)\in\mathcal{E}_G$ indicates that file $u$ is connected to file
$v$ by relation $r\in\mathcal{R}$. Each file node stores the
hierarchy-enriched metadata tuple
$\langle\text{path},\text{schema},\text{summary}\rangle$.
\end{definition}

\subsection{Hierarchy-Aware File Profiling}
\label{susec:profiling}
To instantiate $\mathcal{V}_{file}$ and the hierarchy-enriched metadata
defined above, \sysname{} first traverses the data lake and creates one
node for each physical file. It records the file's full path in its
\textit{path} attribute, thereby preserving its hierarchical context.

\sysname{} then applies format-specific parsers to extract structural
metadata from each file.
Although the available structure varies across data modalities, the
extracted information is normalized as the \textit{schema} attribute
of the corresponding file node. For files whose record- or text-level
content is accessible, the parsers also extract a small content sample,
such as the first few rows of a table or a bounded text preview, to
support subsequent LLM-based summary generation.

The supported data modalities and their extraction strategies include:

\begin{itemize}[leftmargin=*, labelsep=4pt, topsep=4pt]
    \item \textit{Tabular data} (e.g., \texttt{.csv},
    \texttt{.xls/.xlsx}, \texttt{.dat}, and \texttt{.tsv}):
    The Excel parser extracts row and column labels and the first five non-empty rows. Together with the file path and available metadata, they are provided to the LLM for summarization. Fallback strategies, including
    parsing-engine detection and fixed-width parsing, are used to handle
    irregular delimiters and malformed records.

    \item \textit{Spatial data} (e.g., \texttt{.gpkg}):
    The parser extracts layer names, coordinate reference systems,
    geometry types, and attribute schemas.

    \item \textit{Code and scripts} (e.g., \texttt{.py}):
    An abstract syntax tree parser extracts class and function
    definitions together with descriptive docstrings.

    \item \textit{Array and tensor data} (e.g., \texttt{.npy} and
    \texttt{.npz}):
    The parser extracts array keys and shapes.

    \item \textit{Semi-structured and unstructured data}
    (e.g., \texttt{.xml}, \texttt{.json}, \texttt{.hdr}, and
    \texttt{.md}):
    XML-formatted files are converted into bounded tag--value
    representations. Other files are represented by a bounded text
    preview, i.e., their first 2,000 characters. Many files are relatively short, and the
    preview serves as only one input to file summary generation.
    File paths, schemas, and relation-based graph expansion
    provide complementary retrieval signals that may mitigate
    the impact of truncation.
\end{itemize}

\begin{figure}[H]
  \centering
  \begin{minipage}[t]{0.48\columnwidth}
    \vspace{0pt}
    \centering
    \parbox[c][4mm][c]{\linewidth}{
      \centering\textbf{\scriptsize Original XML fragment}}
    \par\vspace{0.5mm}

    \begin{lstlisting}[
      style=tidalcode,
      language=XML,
      basicstyle=\ttfamily\fontsize{5.5}{6.3}\selectfont,
      aboveskip=0pt,
      belowskip=0pt,
      framesep=1.5pt
]
<dataset>
  <title>Wildfire Incidents</title>
  <coverage>
    <region>California</region>
    <year>2020</year>
  </coverage>
</dataset>
    \end{lstlisting}
  \end{minipage}
  \hspace{0.015\columnwidth}
  \begin{minipage}[t]{0.48\columnwidth}
    \vspace{0pt}
    \centering
    \parbox[c][4mm][c]{\linewidth}{
      \centering\textbf{\scriptsize Serialized tag--value representation}}
    \par\vspace{0.5mm}

    \begin{lstlisting}[
      style=tidalcode,
      basicstyle=\ttfamily\fontsize{5.5}{6.3}\selectfont,
      aboveskip=0pt,
      belowskip=0pt,
      framesep=1.5pt
]
dataset:
  title: Wildfire Incidents
  coverage:
    region: California
    year: 2020
    \end{lstlisting}
  \end{minipage}

  \caption{Example of the bounded tag--value representation.}
  \label{fig:xml_tag_value_example}
\end{figure}

Structural metadata alone may not adequately express the semantic
content of a file. For example, abbreviated column names such as
\texttt{CUST\_ID} and \texttt{AMT} provide limited evidence of their
intended meanings. To bridge this semantic gap, \sysname\ employs a
lightweight LLM, \texttt{Qwen3.5-Flash}, to generate a structured
natural-language summary for each file node. The LLM receives the file's
path, extracted schema, and representative content when available. The
generated summary describes the file's core subject, temporal and
spatial coverage, and analytical value, and is stored as its
\textit{summary} attribute.

Finally, for each file node $v_a\in\mathcal{V}_{file}$, we concatenate
the three attributes in
$\langle\text{path},\text{schema},\text{summary}\rangle$ to construct a
hierarchy-enriched textual profile $x_{v_a}$. The profile is encoded
using the dense text encoder $f_{\mathrm{enc}}$:
    $\mathcal{Z}[v_a]
    =
    f_{\mathrm{enc}}(x_{v_a})$.
The resulting embeddings are stored in the file-embedding map
$\mathcal{Z}$ and reused during both typed relation discovery and
online seed recall. This completes the hierarchy-aware file-profiling
stage.

\runex{Running example: file profiling}
Each annual water-quality file becomes a separate node.
Its path preserves the collection context, its schema
describes the recorded fields, and its summary captures
the subject and temporal coverage when available.
The resulting profile distinguishes individual years
while representing their shared water-quality topic.

\subsection{Typed Relation Discovery}
Building on the hierarchy-enriched file nodes produced in
Section~\ref{susec:profiling}, \sysname\ completes the graph index
$\mathcal{G}$ by discovering cross-file logical relations among
files. Let $N = |\mathcal{V}_{file}|$ denote the number of file nodes.
Exhaustively applying LLM-based relation inference to all file pairs
would require $\mathcal{O}(N^2)$ LLM calls. We therefore adopt a two-step
pipeline consisting of \textit{Dual-Path Coarse Recall} and
\textit{LLM-Based Relation Classification}.

\begin{algorithm}[tbp]
\footnotesize
\caption{Offline Construction of the Graph Index}
\label{alg:offline}

\KwIn{
Data lake $\mathcal{D}$;
relation taxonomy $\mathcal{R}$;
dense encoder $f_{\mathrm{enc}}$;
parameters in $\boldsymbol{\theta}$: semantic threshold $\tau_{\mathrm{sem}}$,
structural threshold $\tau_{\mathrm{str}}$
}

\KwOut{
Graph index $\mathcal{G}$;
precomputed file-embedding map $\mathcal{Z}$
}

Initialize $\mathcal{V}_{file}$, $\mathcal{E}_G$,
and $\mathcal{P}_{cand}$ as empty sets,
and $\mathcal{Z}$ as an empty map\;

\tcp{\textcolor{teal}{Step 1: Hierarchy-Aware File Profiling}}
\ForEach{file $a$ returned by $\textsc{Traverse}(\mathcal{D})$}{
    Create file node $v_a$, add it to $\mathcal{V}_{file}$,
    and record $\text{path}(v_a)$\;

    $(\text{schema}(v_a),c_a)
    \gets \textsc{Parse}(a)$\;
    \tcp{$c_a$: bounded representative content extracted from file $a$}

    $\text{summary}(v_a)
    \gets
    \textsc{GenerateSummary}
    \bigl(
        \text{path}(v_a),
        \text{schema}(v_a),
        c_a
    \bigr)$\;

    $x_{v_a}
    \gets
    \text{path}(v_a)
    \oplus
    \text{schema}(v_a)
    \oplus
    \text{summary}(v_a)$\;

    $\mathcal{Z}[v_a]
    \gets f_{\mathrm{enc}}(x_{v_a})$\;
}

\tcp{\textcolor{teal}{Step 2: Typed Relation Discovery}}
\ForEach{$u\in\mathcal{V}_{file}$}{
    $C_{\mathrm{sem}}(u)
    \gets
    \left\{
        v\in\mathcal{V}_{file}\setminus\{u\}
        \;\middle|\;
        \cos\bigl(\mathcal{Z}[u],\mathcal{Z}[v]\bigr)
        \ge\tau_{\mathrm{sem}}
    \right\}$\;

    $C_{\mathrm{str}}(u)
    \gets
    \left\{
        v\in\mathcal{V}_{file}\setminus\{u\}
        \;\middle|\;
        \operatorname{Jaccard}
        \bigl(
            \operatorname{fields}(u),
            \operatorname{fields}(v)
        \bigr)
        \ge\tau_{\mathrm{str}}
    \right\}$\;

    Add the file pairs $\{u,v\}$ for
    $v\in C_{\mathrm{sem}}(u)\cup C_{\mathrm{str}}(u)$
    to $\mathcal{P}_{cand}$\;
}

\ForEach{$\{u,v\}\in\mathcal{P}_{cand}$}{
    $\mathcal{L}_{u,v}
    \gets
    \textsc{ClassifyRelations}(u,v,\mathcal{R})$\;
    \tcp{Each output $(e,\rho_e)$ contains a typed edge and its LLM-generated natural-language rationale}

    \ForEach{$(e,\rho_e)\in\mathcal{L}_{u,v}$}{
        Let $r\in\mathcal{R}$ be the relation type of $e$\;

        $d_e
        \gets
        \operatorname{name}(r)\oplus\rho_e$\;

        $\mathbf{z}_e
        \gets f_{\mathrm{enc}}(d_e)$\;

        Add $e$ with attributes $\rho_e$ and
        $\mathbf{z}_e$ to $\mathcal{E}_G$\;
    }
}

\tcp{\textcolor{teal}{Step 3: Graph Index Assembly}}
$\mathcal{G}
\gets
(\mathcal{V}_{file},\mathcal{E}_G,\mathcal{R})$\;

\Return $\mathcal{G},\mathcal{Z}$\;

\end{algorithm}

For each target file $u$, Dual-Path Coarse Recall retrieves potentially
related files through two complementary signals:

\begin{enumerate}[leftmargin=*, labelsep=4pt, topsep=4pt]
    \item \textit{Dense Semantic Recall:}
    We reuse the file embeddings precomputed during hierarchy-aware
file profiling.
Cosine similarity between file representations is used to
    retrieve semantically related candidates.

    \item \textit{Structural Schema Recall (SSR):}
    Dense embeddings may miss structurally similar files with limited descriptive text.
    We therefore extract schema-field sets from tabular files and supported semi-structured formats, including JSON and XML, using column names, JSON keys, or XML element names.
    We compute the Jaccard similarity between these sets to
    identify candidate file pairs with substantial schema overlap.
    This signal complements dense semantic recall by capturing potential structural compatibility across supported formats.
\end{enumerate}

The candidates returned by the two recall paths are merged to form the
candidate-pair set $\mathcal{P}_{cand}$. For each pair
$\{u,v\}\in\mathcal{P}_{cand}$, \sysname\ provides the LLM-based relation
classifier with the corresponding hierarchy-enriched textual profiles
$x_u$ and $x_v$. The classifier returns a set $\mathcal{L}_{u,v}$ of
validated edge-rationale pairs $(e,\rho_e)$, allowing the same file pair
to instantiate multiple relation types. Each $e=(a,r,b)$, where
$\{a,b\}=\{u,v\}$, is a directed typed edge; $r$ identifies the general
relation class, and $\rho_e$ denotes the
edge-specific natural-language rationale generated by the LLM to explain the relation of type $r$ between files $u$ and $v$.

Table~\ref{tab:relations} summarizes the seven predefined relation
types in $\mathcal{R}$. For clarity, we organize them into two
functional families according to their roles in dataset discovery.
\textit{Operational relations} describe how datasets can be combined
or derived from one another, whereas \textit{contextual relations}
describe how one file explains, decodes, refers to, or aligns with
another. The final column provides an illustrative rationale for an
edge of each type.
Related classifications include the dataset-relationship taxonomy of Lin et al.~\cite{lin2024relationships} and the DataCite relation vocabulary~\cite{dataciteRelationType}; Table~\ref{tab:relations} organizes operational and contextual relations specifically for multi-dataset retrieval.

Each validated relation is added to $\mathcal{E}_G$ as a directed typed
edge $e=(u,r,v)$. We construct its textual edge description as
$d_e=\operatorname{name}(r)\oplus\rho_e$, where
$\operatorname{name}(r)$ is the human-readable relation label and
$\oplus$ denotes text concatenation. We then precompute its embedding
$\mathbf{z}_e=f_{\mathrm{enc}}(d_e)$. The embedding $\mathbf{z}_e$
supports efficient query-to-edge matching in QAER, whereas the relation
type and textual rationale are retained to construct human-readable
traversal provenance for the final reranker. The resulting typed dataset
graph $\mathcal{G}$ is the completed data-discovery-oriented graph index.
Files for which no logical relation is discovered remain as isolated
nodes in $\mathcal{G}$; because their profiles and embeddings are
retained, they remain retrievable through the online seed-recall stage.

\runex{Running example: relation discovery}
Annual water-quality files can become candidate pairs
through semantic similarity between their profiles or,
when their column-name sets overlap sufficiently,
through structural recall. The LLM then labels compatible
pairs as \textit{Union}.

\begin{table*}[t]
  \caption{Typed logical-edge taxonomy ($\mathcal{R}$) with illustrative rationales.}
  \label{tab:relations}
  \renewcommand{\arraystretch}{1.15} 
  \begin{tabular}{@{} l c p{6.5cm} p{6.5cm} @{}}
    \toprule
    \textbf{Edge Type} & \textbf{Notation} & \textbf{Core Definition \& Condition} & \textbf{Illustrative Edge Rationale} \\
    \midrule
    
    \multicolumn{4}{@{}l}{\textbf{\textit{Category 1: Operational Relations}} (Direct tabular operations)} \\
    \addlinespace[0.1cm]
    
    Semantic Join & $r_{join}$ &
    Tables contain semantically compatible keys, allowing corresponding
    records to be matched and their attributes combined. &
    The tables share compatible \texttt{student\_id} fields, so their
    records can be matched and their attributes combined. \\
    
    Union & $r_{union}$ & 
    Tables contain the same type of records and have compatible schemas, allowing their rows to be concatenated. 
    & 
    The annual water-quality tables have aligned columns,
    so their rows can be concatenated.\\
    
    Aggregation & $r_{agg}$ & 
    One file provides a coarser-grained summary of another by combining
    its detailed data into grouped statistics. & 
    The agency situation report aggregates event-level wildfire
    records into county-level weekly statistics.
    \\
    
    \midrule
    \multicolumn{4}{@{}l}{\textbf{\textit{Category 2: Contextual Relations}} (Data interpretation and alignment)} \\
    \addlinespace[0.1cm]

    Dictionary Lookup & $r_{dict}$ &
    One file maps coded values in another file to human-readable labels
    or descriptions. &
    The lookup table decodes beach-type codes in the water-quality table
    as \textit{marine} or \textit{freshwater}. \\

    Metadata Link & $r_{meta}$ &
    One file documents the schema, provenance, or organization of another
    file. &
    The \texttt{.json} file documents the abbreviated fields and
    provenance of the wildfire-events \texttt{.csv} file. \\
    
    Entity Reference & $r_{entity}$ &
    Files refer to the same entities or events but lack compatible keys
    for direct record matching. &
    The reports describe the same disaster event despite using different
    identifiers and lacking a common matching key. \\
    
    Spatial Reference & $r_{spatial}$ &
    One file provides geographic geometries or boundaries for locations
    referenced in another file. &
    The shapefile provides county geometries for the FIPS codes referenced
    by the statistics table. \\
 
 \bottomrule
  \end{tabular}
\end{table*}  
    
    
    

\subsection{Summary and Complexity Analysis}
\label{sec:offline-complexity}

\textbf{Workflow Summary.}
Algorithm~\ref{alg:offline} consolidates the complete offline indexing
workflow described above, from hierarchy-aware profiling and dual-path
candidate generation to typed-edge construction and final index assembly.

\textbf{Complexity Analysis.}
Let $N$ be the number of files, $P$ the number of candidate pairs
retained by dual-path recall, $E$ the number of validated edges, $d$ the
embedding dimension, and $S$ the total amount of parsed content.
Parsing the files and computing their embeddings require
$\mathcal{O}(S+Nd)$ time. The offline LLM workload consists of $N$
summary-generation calls and $P$ relation-classification calls. By
restricting expensive relation inference to the retained candidate
pairs, dual-path recall avoids applying the LLM classifier to all
$\mathcal{O}(N^2)$ file pairs. Encoding the validated edge descriptions
requires $\mathcal{O}(Ed)$ time, and the resulting index occupies
$\mathcal{O}(A+(N+E)d+N+E)$ space, where $A$ is the total size of the
stored textual attributes. These offline operations are parallelizable
across files and candidate pairs.

\section{Online: Query-Driven Retrieval}
\label{sec:online}

Given a query $q$, the online phase uses the graph index $\mathcal{G}$
and file embeddings $\mathcal{Z}$ constructed offline to retrieve a
final file set $S^*$. It proceeds in three stages: embedding-based seed
recall, query-adaptive edge reweighting followed by Personalized
PageRank (PPR) expansion, and provenance-aware LLM reranking.
The following subsections detail each stage.


\subsection{Initial Seed Recall}
The first stage retrieves file nodes directly relevant to
$q$. \sysname\ encodes the query with the same dense encoder used
offline and compares it with the precomputed
file embeddings in $\mathcal{Z}$ using cosine similarity, {\color{reviewcolorfive}via exact
search over a FAISS IndexFlatIP.}\rmeta{R5.O7} The
top-$K_{seed}$ file nodes form the initial seed set
$S_{seed}\subseteq\mathcal{V}_{file}$.

Direct semantic matching may miss complementary files that have low
standalone similarity to the query but are connected to the initial
seeds through query-relevant logical relations. Therefore, $S_{seed}$
serves as the starting point for the query-adaptive multi-hop graph
expansion described next.

\runex{Running example: seed recall}\rmeta{R4.O2,R5.O4}
Embedding-based retrieval
returns 20 seed files, including 18 of the 22 required
annual files and two irrelevant files.
The files for 2004, 2009, 2010, and 2017 are missed,
giving seed precision of 0.900 and recall of 0.818.
This motivates graph expansion to recover the missing
years through cross-file relations.

\subsection{Query-Adaptive Edge Reweighting (QAER)}
Starting from $S_{seed}$, graph expansion should favor logical edges
that align with the analytical intent expressed in $q$. The relevance
of each typed edge is jointly informed by two complementary signals.
Its relation type $r$ captures the general operational or contextual
role of the connection, while its edge-specific rationale $\rho_e$
explains why that relation holds between the particular files $u$ and
$v$. The former provides shared semantics across edges of the same
type, whereas the latter captures the pair-specific context needed to
distinguish their relevance to $q$.

\begin{figure}[tbp]
    \centering
    \includegraphics[width=\linewidth]{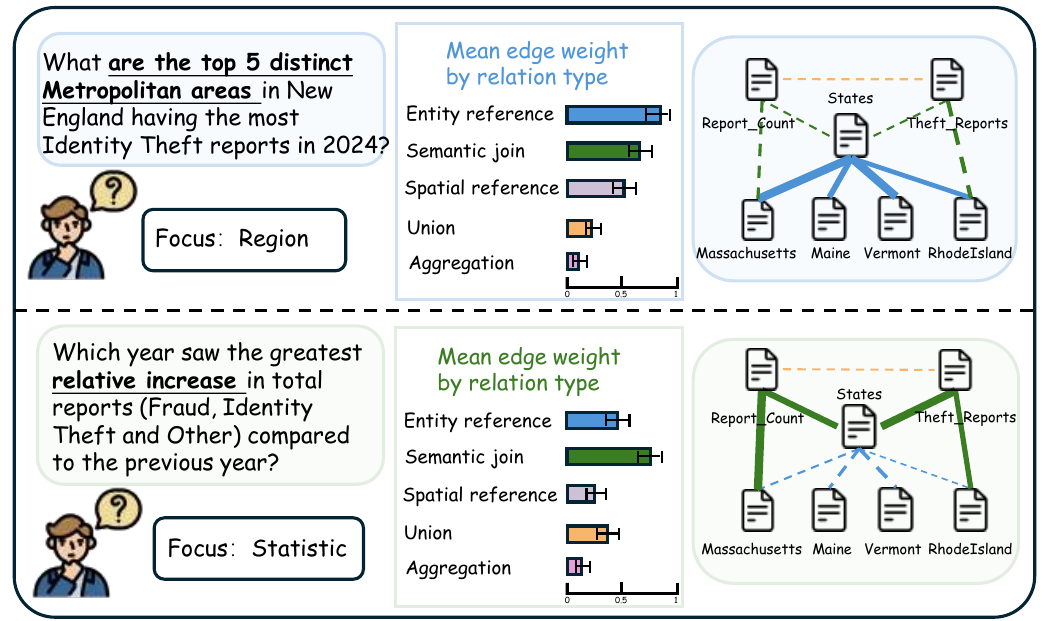}
    \caption{Query-adaptive edge weights for two queries. Edge widths show
    individual weights; bars and error bars show within-type means and
    variation.}\rmeta{R1.M1,R4.M1}
    \label{fig:query_comparison}
\end{figure}

Accordingly, QAER uses the precomputed embedding $\mathbf{z}_e$ of the
joint type-and-rationale description for each edge $e=(u,r,v)$. Given
the query embedding $\mathbf{z}_q$,\rmeta{R4.Q4}{\color{reviewcolorfour} it defines the nonnegative relevance
weight as}
\begin{equation}
    w_e(q)
    =
    \max\left\{
        0,\,
        \cos\bigl(\mathbf{z}_q,\mathbf{z}_e\bigr)
    \right\}.
\end{equation}
This joint representation produces a characteristic two-level pattern.
Because edges of the same type share the relation label, their weights
tend to exhibit similar query-dependent trends. They are not tied,
however, because their edge-specific rationales preserve within-type
variation. Figure~\ref{fig:query_comparison} illustrates both effects:
The region-oriented query assigns
higher weights to \textit{Entity Reference} and \textit{Spatial
Reference} relations, whereas the statistical comparison query places
greater emphasis on \textit{Semantic Join} relations. The bars
summarize relation-type trends, while the error bars and edge widths
highlight the variation across individual edges.
{\color{reviewcolorfour}A low bar\rmeta{R4.Q5} does not imply that the relation type is unimportant to the query, because some edges of that type may have rationales unrelated to it.}

\runex{Running example: edge reweighting}\rmeta{R4.O2,R5.O4}
The query requires coverage of the entire 2002--2023
period, making \textit{Union} edges between compatible
annual files useful for expansion.

The resulting nonnegative edge weights are assembled into a sparse
query-weighted adjacency matrix $W(q)$. If multiple typed edges connect
the same ordered pair of nodes, $W(q)_{u,v}$ is set to their maximum
weight, and one edge attaining this maximum is retained as
$e^*_{u,v}(q)$ for provenance generation. If no such edge exists,
$W(q)_{u,v}$ is set to zero. Row normalization produces $M(q)$, with
rows lacking positive outgoing weight temporarily left as zero:
\begin{equation}
    M(q)_{u,v}
    =
    \begin{cases}
        \displaystyle
        \frac{W(q)_{u,v}}
        {\sum_{v'\in\mathcal{N}_{\mathrm{out}}(u)}
        W(q)_{u,v'}}
        &
        \text{if }
        \sum_{v'\in\mathcal{N}_{\mathrm{out}}(u)}
        W(q)_{u,v'} > 0,
        \\[8pt]
        0
        &
        \text{otherwise},
    \end{cases}
\end{equation}
where $\mathcal{N}_{\mathrm{out}}(u)$ denotes the outgoing neighbors of
$u$ in $\mathcal{G}$. These zero rows are repaired using the
personalization distribution defined next.

\subsection{Query-Adaptive PPR Graph Expansion}

To run Personalized PageRank (PPR)~\cite{HaveliwalaPPR} over the
query-weighted graph, \sysname\ first constructs a personalization, or
restart, vector $\mathbf{s}$ by assigning equal probability mass to the
seed nodes: $\mathbf{s}_v=1/|S_{seed}|$ if $v\in S_{seed}$ and $0$
otherwise. For a node with no positively weighted outgoing edge, the
corresponding zero row of $M(q)$ is replaced with $\mathbf{s}^{\top}$,
causing the walk to return to the seed distribution rather than become
stuck. The PPR vector is initialized as
$\mathbf{p}^{(0)}=\mathbf{s}$. Intuitively, PPR repeatedly follows
query-weighted logical edges while periodically restarting from the
initial seeds.

The relevance scores over the graph nodes are updated for $T$
iterations according to
\begin{equation}
    \mathbf{p}^{(k+1)}
    =
    (1-\alpha)M(q)^{\top}\mathbf{p}^{(k)}
    +\alpha\mathbf{s},
    \qquad k=0,\ldots,T-1,
\end{equation}
where $\alpha\in(0,1)$ is the restart (teleportation) probability. The
first term moves probability mass along the query-weighted edges,
while the second returns it to the initial seeds. Consequently, nodes
reachable from $S_{seed}$ through high-weight multi-hop paths tend to
receive higher PPR scores.

After $T$ iterations, \sysname\ ranks the file nodes in
$\mathcal{V}_{file}\setminus S_{seed}$ by their final scores
$\mathbf{p}^{(T)}$ and selects the top-$K_{ppr}$ nodes to form the
expanded set $S_{exp}$. This set contains complementary file nodes
that may have low standalone similarity to the query but are strongly
connected to the initial seeds through query-relevant paths. They
therefore complement the files found by direct semantic recall.

\runex{Running example: graph expansion}\rmeta{R4.O2,R5.O4}
Over the reweighted graph, the row-normalized transition probabilities
from the 2023 file to the 2010 file and from the 2003
file to the 2009 file are 0.146 and 0.261, respectively.
After $T=28$ iterations, PPR expansion retrieves five
additional files, including the four missing annual
files for 2004, 2009, 2010, and 2017.
The combined 25-file candidate pool therefore covers
all 22 required files, increasing recall from 0.818
to 1.000.

\subsection{Provenance-Aware LLM Reranking}
After query-adaptive PPR expansion, \sysname\ combines the initial
seeds and the graph-expanded file nodes to form the candidate pool
$S_{pool}=S_{seed}\cup S_{exp}$. While the hierarchy-enriched profile
of each candidate describes its content, it does not by itself explain
why an expanded candidate is relevant to the query. Such information
is particularly important for file nodes whose relevance arises from
their multi-hop connections to the initial seeds.

To make these connections explicit, \sysname\ jointly recovers a
representative path from $S_{seed}$ to each expanded file node
$v\in S_{exp}$, selecting the path with the largest product of
query-dependent transition probabilities in $M(q)$. For every
transition $(u,v)$ along this path, the system
retrieves the relation type and textual rationale of the selected edge
$e^*_{u,v}(q)$ that determined $W(q)_{u,v}$. These edge-level
explanations are combined into a concise provenance context describing
how the expanded file is connected to the initial retrieval results and
why the connection is relevant to $q$.

\runex{Running example: reranking}\rmeta{R4.O2,R5.O4}
For an expanded annual file, the provenance context
explains its connection to a retrieved seed through
compatible annual records, helping the reranker assess
its contribution to the requested temporal coverage.
Using the query, file profiles, and traversal evidence,
the reranker retains all 22 required annual files and
removes the three irrelevant candidates.
The final result achieves precision, recall, and F1
of 1.000, as well as an exact match.




\subsection{Summary and Complexity Analysis}
\label{sec:online-complexity}

\textbf{Workflow Summary.}
Algorithm~\ref{alg:retrieval} consolidates the complete online workflow,
from embedding-based seed recall through query-adaptive graph expansion
to provenance-aware LLM reranking.

\begin{algorithm}[h]
\footnotesize
\caption{Online Query-Driven Retrieval over the Graph Index}
\label{alg:retrieval}

\KwIn{Query $q$, data-discovery-oriented graph index $\mathcal{G}$,
precomputed file-embedding map $\mathcal{Z}$, dense encoder
$f_{\mathrm{enc}}$; parameters in $\boldsymbol{\theta}$:\rmeta{R4.O1} seed cutoff $K_{seed}$, PPR expansion cutoff
$K_{ppr}$, teleportation parameter $\alpha$, number of iterations $T$}

\KwOut{Retrieved file set $S^*$}

\tcp{\textcolor{teal}{Stage 1: Initial Seed Recall}}
$\mathbf{z}_q\gets f_{\mathrm{enc}}(q)$\;

$S_{seed}
\gets
\textsc{DenseRetrieve}
(\mathbf{z}_q,\mathcal{Z},K_{seed})$\;

\tcp{\textcolor{teal}{Stage 2: QAER \& PPR Expansion}}
Initialize $\mathbf{s}$ uniformly over $S_{seed}$ and set all other
entries to zero\;

Initialize a sparse edge-weight map $W(q)$ with default value zero\;

Initialize the selected-edge map $e^*(q)$ with \textsc{None}\;

\ForEach{edge $e=(u,r,v)\in\mathcal{E}_G$}{
    $w_e(q)
    \gets
    \max
    \left\{
        0,\,
        \cos
        \bigl(
            \mathbf{z}_q,
            \mathbf{z}_e
        \bigr)
    \right\}$\;

    \If{$w_e(q)>W(q)_{u,v}$}{
        $W(q)_{u,v}\gets w_e(q)$\;
        $e^*_{u,v}(q)\gets e$\;
    }
}

$M(q)
\gets
\textsc{RowNormalize}
\bigl(W(q)\bigr)$\;

\ForEach{$u\in\mathcal{V}_{file}$ with no positive-weight outgoing edge}{
    $M(q)_{u,:}\gets\mathbf{s}^{\top}$\;
}

$\mathbf{p}^{(0)}\gets\mathbf{s}$\;

\For{$k\gets0$ \KwTo $T-1$}{
    $\mathbf{p}^{(k+1)}
    \gets
    (1-\alpha)M(q)^{\top}\mathbf{p}^{(k)}
    +\alpha\mathbf{s}$\;
}

$S_{exp}
\gets
\textsc{TopKNodes}
\bigl(
    \mathbf{p}^{(T)},
    \mathcal{V}_{file}\setminus S_{seed},
    K_{ppr}
\bigr)$\;

\tcp{\textcolor{teal}{Stage 3: Provenance-Aware LLM Reranking}}
$S_{pool}\gets S_{seed}\cup S_{exp}$\;

$P_{context}
\gets
\textsc{GenerateProvenance}
\bigl(
    S_{seed},
    S_{exp},
    \mathcal{G},
    M(q),
    e^*(q)
\bigr)$\;

$S^*
\gets
\textsc{LLMRerank}
\bigl(
    q,
    S_{pool},
    \mathcal{G},
    P_{context}
\bigr)$\;

\Return $S^*$\;
\end{algorithm}

\textbf{Complexity Analysis.}
Let $N=|\mathcal{V}_{file}|$, $E=|\mathcal{E}_G|$, $d$ be the embedding
dimension, and $T$ the number of PPR iterations. Let
$K=|S_{pool}|\leq K_{seed}+K_{ppr}$ denote the reranking-pool size.
Exact seed scoring and QAER require $\mathcal{O}(Nd)$ and
$\mathcal{O}(Ed)$ time, respectively, while sparse PPR, with zero-row
restarts handled implicitly, costs $\mathcal{O}(T(N+E))$. The only
online LLM step reranks this $K$-candidate pool rather than all $N$
files. Provenance paths for all expanded nodes are recovered jointly in
one sparse path-recovery pass over $M(q)$; in our setting, this
scalar-weight operation is lower-order than high-dimensional QAER edge
scoring and is omitted from the leading term. Thus, the total
query-time cost is
$\mathcal{O}(Nd+Ed+T(N+E))+C_{\mathrm{rerank}}(K)$, where
$C_{\mathrm{rerank}}(K)$ denotes the cost of reranking this bounded pool,
with
$\mathcal{O}(N+E+d)$ additional space. For sparse graphs
($E=\mathcal{O}(N)$) and fixed $d$ and $T$, the non-LLM computation is
linear in the graph size; the embedding comparisons are also batchable
and seed recall can be accelerated with an approximate vector index.

\section{Experimental Evaluation}
\label{sec:experiments}

Our experimental evaluation is designed to answer the following core Research Questions (RQs):
\begin{itemize}[leftmargin=*, labelsep=4pt, topsep=4pt]
    \item \textbf{RQ1 (End-to-End Performance):} How does \sysname\ compare with representative retrieval baselines across heterogeneous data collections?
    \item \textbf{RQ2 (Component Contributions):} How do graph expansion, QAER, and provenance-aware LLM reranking contribute to retrieval quality?
    \item \textbf{RQ3 (Multi-Hop Retrieval):} How do the components of \sysname\ work together to recover all datasets?
    \item \textbf{RQ4 (Efficiency and Cost):} What are the offline indexing and online retrieval costs of \sysname, and how do they scale?
    \item \textbf{RQ5 (Parameter Sensitivity):} How sensitive is \sysname\ to $K_{seed}$, $K_{ppr}$, and $\alpha$?
\end{itemize}

\subsection{Experimental Setup}
\textbf{Benchmark Collections.}
We evaluate \sysname\ on five benchmark collections covering
heterogeneous data lakes, relational databases, metadata-rich
repositories, and table-discovery tasks. As summarized in Table~\ref{tab:dataset_statistics},
the collections differ in scale and in the average
number of files required per query. In all
collections, the query-associated relevant files constitute the ground-truth set.

\begin{itemize}[leftmargin=*, labelsep=4pt, topsep=4pt]
    \item \textbf{KramaBench:}
    A benchmark~\cite{lai2025KramaBench} for
    AI systems on data-intensive pipelines, used unchanged. It contains heterogeneous
    file formats, including \texttt{.csv}, \texttt{.gpkg},
    \texttt{.parquet}, \texttt{.json}, \texttt{.xml}, and unstructured text files, across domains
    such as environment, legal, and wildfire.

    \item \textbf{BIRD-Adapted:}
    Adapted from BIRD~\cite{li2024can}, this collection reorganizes
    the relational data of the six largest BIRD domains
    (\textit{Movie}, \textit{Software}, \textit{University},
    \textit{Retail}, \textit{Sport}, and \textit{Geography}) into one data lake per domain and reuses the original questions.

    \item \textbf{ACORDAR-Derived:}
    Derived from the ACORDAR test collection~\cite{chen2024acordar2},
    designed for ad-hoc content-based dataset
    retrieval. We use its human-annotated content summaries to
    construct file-level profiles and preserve its
    query-level relevance judgments.

    \item \textbf{SANTOS-Adapted:}
Adapted from SANTOS Small~\cite{santos}, a table-union
search benchmark whose queries are tables. For each of 20
selected query tables, an LLM summarizes its content, and the
summary is turned into a natural-language analytical task
asking for all tables in the corpus that can be
unioned together to support the described analysis. Because
the task requests all compatible
tables rather than a minimum sufficient subset, the original
union annotations serve as the ground truth.

\item \textbf{WikiJoin-Adapted:}
Adapted from WikiJoin~\cite{lakebench}, a joinable-table
search benchmark, using the Small subset adopted by
TEmBed~\cite{tembed}. We construct 20 tasks in the same way,
each asking for all tables that can be joined together, and use the original join
annotations as the
ground truth. For both benchmarks, we manually verify each
task and its ground-truth set and retain all remaining tables as distractors.

\end{itemize}

SANTOS-A and WikiJoin-A support the comparison with dataset-discovery methods in RQ1. Because they have only 20 queries each, the remaining analyses focus on Krama, BIRD-A, and ACORDAR-D.

\begin{table}[!t]
\centering
\small
\setlength{\tabcolsep}{4pt}
\caption{Statistics of the evaluation benchmarks.}
\label{tab:dataset_statistics}
\begin{tabular}{llrrr}
\toprule
Benchmark & Abbr. & Files & Queries
& \shortstack{Avg. Required\\Files/Query} \\
\midrule
KramaBench       & Krama     & 1,745  & 104 & 2.99  \\
BIRD-Adapted     & BIRD-A    & 306    & 94  & 2.23  \\
ACORDAR-Derived  & ACORDAR-D & 31,589 & 510 & 12.54 \\
SANTOS-Adapted   & SANTOS-A  & 550    & 20  & 13.20 \\
WikiJoin-Adapted & WikiJoin-A & 659    & 20  & 6.70  \\
\bottomrule
\end{tabular}
\end{table}

\textbf{Baselines.}
We compare \sysname\ with ten representative baselines spanning flat,
tree-based, graph-based, agentic, and table-discovery retrieval paradigms. All methods
operate on the same file collection and query set. For baselines that cannot directly process heterogeneous datasets, we provide the same
hierarchy-enriched textual profiles constructed during the offline profiling stage of \sysname{}. All outputs are mapped
back to file-level sets before evaluation.

\begin{enumerate}[leftmargin=*, labelsep=4pt, topsep=4pt]
    \item \textbf{BM25~\cite{robertson2009probabilistic}:}
    A sparse lexical retriever that ranks the
    file profiles by their match with the query.

    \item \textbf{Dense Embedding~\cite{karpukhin2020dense}:}
    A flat semantic retriever that ranks the same
    profiles by cosine similarity, using the encoder of \sysname\ for a controlled
    comparison.

    \item \textbf{RAPTOR~\cite{sarthi2024raptor}:}
    A tree-based retrieval framework that recursively clusters and
    summarizes retrieval units. At query time, RAPTOR retrieves both leaf and summary
    nodes; retrieved summary nodes are resolved to their descendant
    files.

    \item \textbf{HippoRAG2~
    \cite{gutierrez2025ragmemorynonparametriccontinual}:}
    A graph-based retrieval framework that constructs a knowledge graph
    from textual retrieval units and applies Personalized PageRank to
    propagate relevance from query-matched seed entities to connected
    multi-hop evidence.

    \item \textbf{CRAG~\cite{yan2024correctiveretrievalaugmentedgeneration}:}
    An agentic retrieval framework that evaluates the quality of
    initially retrieved items and applies one of three corrective actions according to the evaluation.

    \item \textbf{CoDaKG~\cite{shi2026CBDKG}:}
    A dataset-graph retrieval framework that enriches heterogeneous dataset
    metadata with content-derived relations, including
    \textit{schemaOverlap}, \textit{dataOverlap}, \textit{replica},
    and \textit{version}. It uses these
    graph signals to rerank dataset-search results.

    \item \textbf{ConnectionLens~\cite{anadiotis2022graph,chanial2018connectionlens}: }
    A graph-based keyword retrieval framework that integrates
    heterogeneous data into a unified graph through structural links
    and entity matching. It retrieves answer trees connecting query
    keywords. In our adaptation, the provenance of the highest-scoring
    answer tree is mapped back to source files.

    \item \textbf{JOSIE-adapted~\cite{zhu2019josie}:}
    A set-overlap retriever for discovering joinable tables through
    cost-based set reads and inverted-index probes. In our adaptation,
    TF--IDF selects five query-relevant seed columns, whose values form
    the query set. Column-level results are aggregated into a top-10
    file ranking using seed relevance and normalized overlap scores.

    \item \textbf{STARMIE-adapted~\cite{fan2023semantics}:}
    A semantic table-union retriever that learns contextualized column
    representations through contrastive learning. In our adaptation,
    each natural-language question is represented as a synthetic
    one-column query table. Its representation is matched against corpus columns, and we remove the final top-10 truncation, which otherwise yields zero scores.

    \item \textbf{HyperJoin-adapted~\cite{liu2026hyperjoin}:}
    A hypergraph-based joinable-table retriever that learns column
    representations and applies maximum-spanning-tree reranking.
    As in JOSIE-adapted, TF--IDF selects five seed columns; their
    retrieved candidates are reranked and aggregated into a top-10
    file ranking using reciprocal-rank fusion. We reconstruct
    preprocessing and graph components absent from the code version
    used and report an adapted rather than author-verified reproduction.

\end{enumerate}

\textbf{Evaluation Metrics.}
Given the ground-truth set of required datasets $S_{gt}$ and the
predicted set $S_{pred}$, we compute the following metrics for each
query and report their macro averages across all evaluation queries:
\begin{itemize}[leftmargin=*, labelsep=4pt, topsep=4pt]
    \item \textbf{Recall:} $\frac{|S_{gt} \cap S_{pred}|}{|S_{gt}|}$,
    which measures coverage of the required datasets.
    \item \textbf{Precision:} $\frac{|S_{gt} \cap S_{pred}|}{|S_{pred}|}$,
    which measures the proportion of retrieved datasets that are
    relevant.
    \item \textbf{F1-score:} $2 \times \frac{\text{Precision} \times \text{Recall}}{\text{Precision} + \text{Recall}}$, the harmonic mean of Precision and Recall.
    \item \textbf{Jaccard Similarity:} $\frac{|S_{gt} \cap S_{pred}|}{|S_{gt} \cup S_{pred}|}$, measuring set overlap by intersection over union.
    \item \textbf{Exact Match (EM):}
    $\mathbb{I}(S_{pred}=S_{gt})$, indicating whether the predicted set
    exactly matches the ground truth.
\end{itemize}

\textbf{Implementation and Model Configurations.}
All experiments are conducted on a Linux workstation equipped with an
Intel Xeon Gold 6330 CPU, 1~TB of RAM, and an NVIDIA RTX A5000 GPU with
24~GB of memory. Embedding generation and LLM inference are performed
through cloud APIs, whereas file parsing, cosine and Jaccard similarity
computation, vector ranking, QAER, and PPR are executed locally.

We use \texttt{text-embedding-v4} as the shared dense encoder for file
profiles, edge rationales, and user queries. During offline indexing,
\texttt{Qwen3.5-Flash} performs file-summary generation and typed-relation
classification. During online retrieval, \texttt{Qwen3.7-Max} performs
provenance-aware reranking. We set the semantic-recall threshold to
$\tau_{\mathrm{sem}}=0.75$ and the structural-recall threshold to
$\tau_{\mathrm{str}}=0.6$. For the main experiments, we use
$K_{seed}=20$ on all benchmarks, with $K_{ppr}=5$ on Krama, BIRD-A,
SANTOS-A, and WikiJoin-A and $K_{ppr}=50$ on ACORDAR-D.
Because they require many pipeline runs, the SSR and embedding-sensitivity experiments use the lower-cost \texttt{Qwen3.7-Flash} for reranking; their scores are comparable within each table but not with Table~\ref{tab:main_results}.

\begin{table*}[t]
  \centering
  \caption{End-to-end retrieval performance (\%). P, R, and EM denote
  Precision, Recall, and Exact Match. Best and second-best results are
  \textbf{bold} and \underline{underlined}, respectively.
  Table-discovery baselines use adapted natural-language, file-level
  retrieval interfaces. Complete results, including Jaccard similarity,
  are provided in the supplementary material.}
  \label{tab:main_results}
  \scriptsize
  \setlength{\tabcolsep}{1.5pt}
  \renewcommand{\arraystretch}{1.05}
  \begin{tabular*}{\textwidth}{@{\extracolsep{\fill}}l*{20}{c}@{}}
    \toprule
     & \multicolumn{4}{c}{\textbf{Krama}} & \multicolumn{4}{c}{\textbf{BIRD-A}} & \multicolumn{4}{c}{\textbf{ACORDAR-D}} & \multicolumn{4}{c}{\textbf{SANTOS-A}} & \multicolumn{4}{c}{\textbf{WikiJoin-A}} \\
    \cmidrule(lr){2-5} \cmidrule(lr){6-9} \cmidrule(lr){10-13} \cmidrule(lr){14-17} \cmidrule(lr){18-21}
    \textbf{Method} & P & R & F1 & EM & P & R & F1 & EM & P & R & F1 & EM & P & R & F1 & EM & P & R & F1 & EM \\
    \midrule
    BM25 & 39.49 & 31.44 & 33.75 & 9.41 & 32.06 & 19.01 & 23.05 & 2.98 & 28.63 & 9.44 & 11.85 & 0.98 & 66.43 & 36.18 & 42.90 & 5.00 & 53.55 & 53.90 & 50.20 & 5.00 \\
    Dense Embedding & 30.19 & 59.99 & 37.01 & 6.11 & 25.74 & 42.28 & 28.72 & 0.76 & \underline{30.26} & 9.49 & \underline{12.53} & 0.20 & 68.75 & 83.09 & \underline{69.81} & 10.00 & 39.22 & 69.85 & 42.69 & 0.00 \\
    RAPTOR & 32.30 & 28.07 & 29.09 & 20.55 & 43.62 & 40.14 & 40.53 & 9.50 & 2.38 & 9.50 & 3.81 & 0.20 & 81.67 & 31.99 & 44.34 & 0.00 & 7.50 & 0.91 & 1.62 & 0.00 \\
    HippoRAG2 & \underline{61.27} & 51.93 & \underline{53.84} & 29.95 & \underline{57.15} & 57.62 & \underline{56.06} & 31.61 & 25.98 & 7.10 & 9.67 & 0.24 & \textbf{100.00} & 40.07 & 56.81 & 0.00 & 91.00 & 55.53 & 65.07 & 20.00 \\
    CRAG & 45.49 & 39.19 & 41.24 & \underline{30.65} & 52.41 & 45.65 & 47.38 & \underline{33.41} & 29.07 & 9.33 & 12.40 & \underline{1.18} & 80.00 & 58.13 & 65.99 & 5.00 & \underline{91.07} & 84.99 & \underline{85.74} & \underline{40.00} \\
    CoDaKG & 14.35 & \textbf{79.57} & 21.47 & 0.00 & 35.18 & \textbf{98.76} & 48.22 & 3.19 & 8.61 & \textbf{16.67} & 9.90 & 0.00 & 49.75 & 77.83 & 59.74 & 0.00 & 24.50 & 88.22 & 34.19 & 0.00 \\
    JOSIE & 16.36 & 51.02 & 21.92 & 0.00 & 38.71 & 84.93 & 50.94 & 3.19 & 6.16 & 5.95 & 5.19 & 0.00 & 27.27 & 41.08 & 30.31 & \underline{15.00} & 32.88 & 54.44 & 34.75 & 0.00 \\
    STARMIE & 13.15 & 38.72 & 17.03 & 0.00 & 34.19 & 82.98 & 46.05 & 3.19 & 8.80 & 8.94 & 7.30 & 0.00 & 2.40 & \textbf{100.00} & 4.68 & 0.00 & 1.02 & \textbf{100.00} & 1.99& 0.00 \\
    HyperJoin & 15.86 & 55.74 & 21.80 & 0.00 & 36.10 & \underline{89.98} & 49.06 & 3.19 & 7.43 & 8.15 & 6.52 & 0.00 & 22.59 & 40.00 & 26.10 & \underline{15.00} & 25.50 & 42.59 & 26.32 & 0.00 \\
    ConnectionLens & 15.00 & 13.33 & 13.89 & 11.67 & 6.25 & 2.78 & 3.82 & 0.00 & 0.00 & 0.00 & 0.00 & 0.00 & 0.00 & 0.00 & 0.00 & 0.00 & 3.57 & 2.50 & 2.94 & 0.00 \\
    \midrule
    \rowcolor{blue!5}
    \textbf{\sysname{} (Ours)} & \textbf{85.84} & \underline{76.88} & \textbf{79.52} & \textbf{56.34} & \textbf{79.43} & 79.84 & \textbf{78.38} & \textbf{57.05} & \textbf{30.58} & \underline{13.70} & \textbf{14.89} & \textbf{1.58} & \underline{97.61} & \underline{99.03} & \textbf{97.89} & \textbf{90.00} & \textbf{91.92} & \underline{95.57} & \textbf{93.08} & \textbf{65.00} \\
    \bottomrule
  \end{tabular*}
\end{table*}

\subsection{End-to-End Performance (RQ1)}
To answer RQ1, we evaluated \sysname\ against ten baselines, ranging from widely adopted industry standards to recent structure-aware retrieval frameworks and adapted table-discovery methods. Table~\ref{tab:main_results} presents the quantitative results across our five benchmark datasets.

\textbf{Limitations of Existing Baselines.}
Flat retrievers may miss auxiliary files with weak standalone
query similarity, while structural and table-discovery baselines capture generic connectivity or join/union compatibility.
However, these signals alone are insufficient to determine which datasets jointly support a specific analytical task, potentially leading to incomplete or overly broad retrieval results and limiting
exact-set recovery.

\textbf{Superiority of \sysname.}
\sysname\ achieves the best F1 and EM on all five benchmarks. First, its data-discovery-oriented graph index overcomes RAPTOR's structural isolation by capturing operational and contextual relations specifically designed for dataset discovery. Then, QAER reweights the typed logical edges according to the query, pruning the unguided topological noise that plagues HippoRAG2.
Scores on ACORDAR-D are low for all methods, likely because of its large search space, missing summaries for 4,345 files, and incomplete annotations.

\subsection{Component Ablation (RQ2)}
To quantify the contribution of each major component, we conduct a
component-wise ablation study. The full pipeline combines
embedding-based seed retrieval, QAER-guided PPR expansion, candidate
union, and provenance-aware LLM reranking. We evaluate the complete
system alongside the following ablated variants.

\begin{itemize}[leftmargin=*, labelsep=4pt, topsep=4pt]
    \item \textbf{w/o Graph Expansion:} Disables the entire graph-expansion stage, including QAER and reweighted PPR. The seeds are passed directly to the LLM reranker. This variant evaluates whether graph-based expansion recovers relevant files beyond those identified through semantic similarity alone.

    \item \textbf{w/o QAER:} Retains PPR-based graph expansion but replaces the query-adaptive edge weights with uniform weights. This isolates the contribution of query-adaptive edge reweighting.

    \item \textbf{w/o LLM Reranking:} Returns the union of the embedding seeds and graph-expanded candidates without final reranking. This isolates the contribution of the provenance-aware LLM reranker.

    \item \textbf{Full Pipeline (\sysname):} The complete system combining embedding retrieval, QAER-guided graph expansion, and provenance-aware LLM reranking.
\end{itemize}

\begin{figure*}[t]
\centering
\small
\linespread{0.9}\selectfont
\begin{tcolorbox}[ragstyle,
  title={Multi-hop retrieval: a biomedical case study},
  top=1mm,bottom=1mm,before skip=0pt,after skip=2pt]
\textbf{Question:} Which protein sites are found to be hyperactivated in
CNV-high endometroid samples and are targeted by FDA-approved drugs?

\smallskip
\textbf{Ground truth and evidence chain:}
\texttt{M1} (clinical metadata)
$\rightarrow$ \texttt{H} (protein activations)
$\rightarrow$ \texttt{M6} (FDA-approved drug targets).

{\footnotesize
\texttt{M\textit{i}} denotes
\texttt{1-s2.0-S0092867420301070-mmc\textit{i}.xlsx}
($i=1,\ldots,7$); \texttt{H} denotes \texttt{hyperactivated.csv}.}

\smallskip
\noindent\begin{minipage}[t]{0.49\linewidth}
\vspace{0pt}
\textbf{Retrieval trace}
\begin{enumerate}[leftmargin=1.2em,nosep]
\item \textbf{Seed recall:} Finds \texttt{H}, but misses
the opaque filenames \texttt{M1} and \texttt{M6}.
\item \textbf{QAER + PPR:} Follows Semantic Join edges,
expanding the pool to eight candidate files.
\item \textbf{Reranking:} Uses file profiles and traversal evidence
to remove five irrelevant files and retain
$\{\texttt{M1},\texttt{H},\texttt{M6}\}$.
\end{enumerate}
\end{minipage}\hfill
\begin{minipage}[t]{0.49\linewidth}
\vspace{0pt}
\textbf{Component effects in this case}
\begin{itemize}[leftmargin=1em,nosep]
\item \textbf{w/o expansion:} Retains \texttt{H}, misses
\texttt{M1}/\texttt{M6}; F1$=0.40$.
\item \textbf{w/o QAER:} Static PPR favors high-degree
neighbors; no target file retrieved (F1$=0$).
\item \textbf{w/o reranking:} Returns all eight candidates;
Recall$=1.00$, F1$=0.545$.
\item \textbf{Full TIDAL:} Returns exactly the ground-truth set;
P$=$R$=$F1$=1.00$, EM$=1$.
\end{itemize}
\end{minipage}

\smallskip
\textbf{Baseline outputs}
\par\smallskip
\begingroup
\renewcommand{\arraystretch}{1.08}
\setlength{\tabcolsep}{3pt}
\noindent
\begin{tabular*}{\linewidth}{@{\extracolsep{\fill}}llrrr@{}}
\toprule
\textbf{Method(s)} & \textbf{Retrieved set}
& \textbf{P (\%)} & \textbf{R (\%)} & \textbf{F1 (\%)} \\
\midrule
BM25
& \texttt{M4}, \textcolor{cyan}{\texttt{M6}}
& 50.00 & 33.33 & 40.00 \\
Dense Embedding
& \texttt{M4, M2}, \textcolor{cyan}{\texttt{M6}}
& 33.33 & 33.33 & 33.33 \\
RAPTOR / ConnectionLens
& \textcolor{cyan}{\texttt{M6}}
& 100.00 & 33.33 & 50.00 \\
HippoRAG2
& \textcolor{cyan}{\texttt{M6, H, M1}}
& 100.00 & 100.00 & 100.00 \\
CRAG
& \textcolor{cyan}{\texttt{M6, H}}
& 100.00 & 66.67 & 80.00 \\
CoDaKG / HyperJoin-adapted / STARMIE-adapted
& All 8
& 37.50 & 100.00 & 54.55 \\
JOSIE-adapted
& \texttt{M4}, \textcolor{cyan}{\texttt{M6}}, \texttt{M3, M7}
& 25.00 & 33.33 & 28.57 \\
\bottomrule
\end{tabular*}
\par\endgroup
\smallskip
{\footnotesize\color{gray}
Outputs are unordered file sets; All 8 denotes
$\{\texttt{M1},\ldots,\texttt{M7},\texttt{H}\}$.
P and R denote precision and recall; scores are computed at file granularity.
}

\end{tcolorbox}
\caption{Multi-hop biomedical case study.
\textcolor{cyan}{Cyan} marks correctly retrieved datasets.}
\label{fig:case-biomedical}
\end{figure*}

\textbf{Analysis of Results.}
Table~\ref{tab:ablation} shows that the three components play
complementary roles: graph expansion primarily improves recall, QAER
improves the relevance of graph-expanded candidates, and LLM reranking
converts the high-recall candidate pool into a precise final result.
Among the evaluated ablations, removing LLM reranking causes by far the
largest F1 degradation on Krama and BIRD-A. We make three key
observations.

\begin{table}[t]
    \centering
    \caption{Component ablation results. Within-benchmark best values are
    \textbf{bold}.}
    \label{tab:ablation}
    \resizebox{\columnwidth}{!}{%
    \begin{tabular}{@{}lcccc@{}}
        \toprule
        \textbf{Variant}
        & \textbf{Precision}
        & \textbf{Recall}
        & \textbf{F1}
        & \textbf{EM} \\
        \midrule

        \multicolumn{5}{c}{
        \cellcolor{gray!10}\textit{Krama (average over six domains)}
        } \\
        \midrule
        w/o Graph Expansion
        & 77.16\% & 74.38\% & 73.46\% & 51.89\% \\

        w/o QAER
        & 84.38\% & 72.13\% & 74.74\% & 42.94\% \\

        w/o LLM Reranking
        & 11.40\% & \textbf{98.50\%} & 16.79\% & 0.00\% \\

        \textbf{Full Pipeline (\sysname)}
        & \textbf{85.84\%}
        & 76.88\%
        & \textbf{79.52\%}
        & \textbf{56.34\%} \\
        \midrule

        \multicolumn{5}{c}{
        \cellcolor{gray!10}\textit{BIRD-A (average over six domains)}
        } \\
        \midrule
        w/o Graph Expansion
        & 72.91\% & 70.36\% & 70.07\% & 46.95\% \\

        w/o QAER
        & 70.18\% & 73.14\% & 70.20\% & 46.12\% \\

        w/o LLM Reranking
        & 9.29\% & \textbf{95.67\%} & 16.79\% & 0.00\% \\

        \textbf{Full Pipeline (\sysname)}
        & \textbf{79.43\%}
        & 79.84\%
        & \textbf{78.38\%}
        & \textbf{57.05\%} \\
        \midrule

        \multicolumn{5}{c}{
        \cellcolor{gray!10}\textit{ACORDAR-D}
        } \\
        \midrule
        w/o Graph Expansion
        & 16.56\% & 12.90\% & 11.75\% & 0.20\% \\

        w/o QAER
        & 16.91\% & 12.79\% & 11.58\% & 0.20\% \\

        w/o LLM Reranking
        & 21.57\% & 12.25\% & 12.75\% & 0.00\% \\

        \textbf{Full Pipeline (\sysname)}
        & \textbf{30.58\%}
        & \textbf{13.70\%}
        & \textbf{14.89\%}
        & \textbf{1.58\%} \\
        \bottomrule
    \end{tabular}%
    }
\end{table}

\textbf{1) LLM reranking is critical for candidate filtering.}
Without LLM reranking, recall rises to 98.50\% on Krama and
95.67\% on BIRD-A, but precision falls to 11.40\% and 9.29\%.
This reduces F1 by 62.73\% and 61.59\%, respectively,
and lowers EM to zero, demonstrating the reranker's role in filtering
graph-induced noise.

\textbf{2) QAER improves graph traversal.}
Replacing query-adaptive edge weights with uniform weights reduces F1
by 4.78\% on Krama and 8.18\% on BIRD-A, with corresponding
EM drops of 13.40\% and 10.93\%. This confirms that QAER prioritizes more
relevant graph neighbors.

\textbf{3) Graph expansion improves recall.}
Graph expansion raises recall by 2.50\% on Krama and 9.48\% on
BIRD-A, yielding F1 gains of 6.06 and 8.31\%.
This demonstrates its ability to recover relevant files missed by
direct semantic retrieval.

\paragraph{Effect of Structural Schema Recall.}
Table~\ref{tab:ssr_two_stages} evaluates SSR at both the
candidate-pair and end-to-end retrieval stages.
SSR availability among recalled files is 34.32\% on Krama
and 100.00\% on BIRD-A. Combining semantic and structural
recall achieves the highest candidate-pair recall and F1
on both benchmarks. Enabling SSR also improves end-to-end
F1 from 51.38\% to 52.88\% on Krama and from 56.80\% to
59.01\% on BIRD-A.
SSR is unavailable on ACORDAR-D because its provided
textual summaries do not expose extractable
schema signatures; candidate generation therefore
relies entirely on the semantic branch.

\begin{table}[t]
\centering
\captionsetup{skip=2pt}
\caption{SSR effects on candidate-pair (Pair) and end-to-end
(E2E) retrieval with Qwen3.7-Flash fixed.}
\label{tab:ssr_two_stages}
\scriptsize
\setlength{\tabcolsep}{2pt}
\renewcommand{\arraystretch}{1.05}
\setlength{\aboverulesep}{1pt}
\setlength{\belowrulesep}{1pt}

\begin{tabular*}{\columnwidth}{@{\extracolsep{\fill}}lcllrrr@{}}
\toprule
\textbf{Dataset} & \textbf{Availability}
& \textbf{Stage} & \textbf{Setting}
& \textbf{Precision} & \textbf{Recall} & \textbf{F1} \\
\midrule

\multirow{5}{*}{Krama}
& \multirow{5}{*}{34.32\%}
& \multirow{3}{*}{Pair}
& Semantic
& \textbf{81.30\%} & 10.77\% & 13.32\% \\
& & & Structural
& 47.46\% & 61.81\% & 39.28\% \\
& & & Dual
& 53.15\% & \textbf{66.64\%} & \textbf{43.65\%} \\
\cmidrule(lr){3-7}
& & \multirow{2}{*}{E2E}
& w/o SSR
& 54.89\% & 53.18\% & 51.38\% \\
& & & w/ SSR
& \textbf{55.43\%} & \textbf{55.21\%} & \textbf{52.88\%} \\
\midrule

\multirow{5}{*}{BIRD-A}
& \multirow{5}{*}{100.00\%}
& \multirow{3}{*}{Pair}
& Semantic
& 18.67\% & 26.39\% & 19.35\% \\
& & & Structural
& 5.16\% & 7.55\% & 6.29\% \\
& & & Dual
& \textbf{20.62\%} & \textbf{29.35\%} & \textbf{23.18\%} \\
\cmidrule(lr){3-7}
& & \multirow{2}{*}{E2E}
& w/o SSR
& 60.99\% & 56.65\% & 56.80\% \\
& & & w/ SSR
& \textbf{62.48\%} & \textbf{59.84\%} & \textbf{59.01\%} \\
\bottomrule
\end{tabular*}
\end{table}

\subsection{Multi-Hop Dataset Retrieval (RQ3)}
Beyond aggregate retrieval metrics, we examine whether \sysname\ can
recover complementary datasets whose relevance is revealed only through
cross-file relations. We present a representative biomedical case in
Figure~\ref{fig:case-biomedical}, where the required files have opaque
names and weak direct semantic overlap with the query.

As shown in Figure~\ref{fig:case-biomedical}, reranking the embedding seeds without graph expansion
retains \texttt{hyperactivated} but misses the two opaque target files. QAER-guided graph expansion
recovers the missing files through query-relevant semantic-join paths,
while provenance-aware reranking removes five unrelated graph neighbors.
The resulting three-file set exactly matches the ground truth. This case
illustrates how graph traversal complements direct semantic retrieval
when the relevance of a dataset is evident only through its relations
to other files.

\subsection{Efficiency and Cost Analysis (RQ4)}
We evaluate both the one-time cost of offline index construction and
the recurring cost of online retrieval. For each stage, we report
wall-clock time and LLM token consumption across Krama, BIRD-A, and ACORDAR-D.
CRAG is omitted from the offline ACORDAR-D comparison because it uses the official content summaries. CoDaKG is omitted from the online comparison because it reranks with BM25 instead of an LLM.

\begin{figure}[htbp]
    \centering
    \includegraphics[width=\columnwidth]{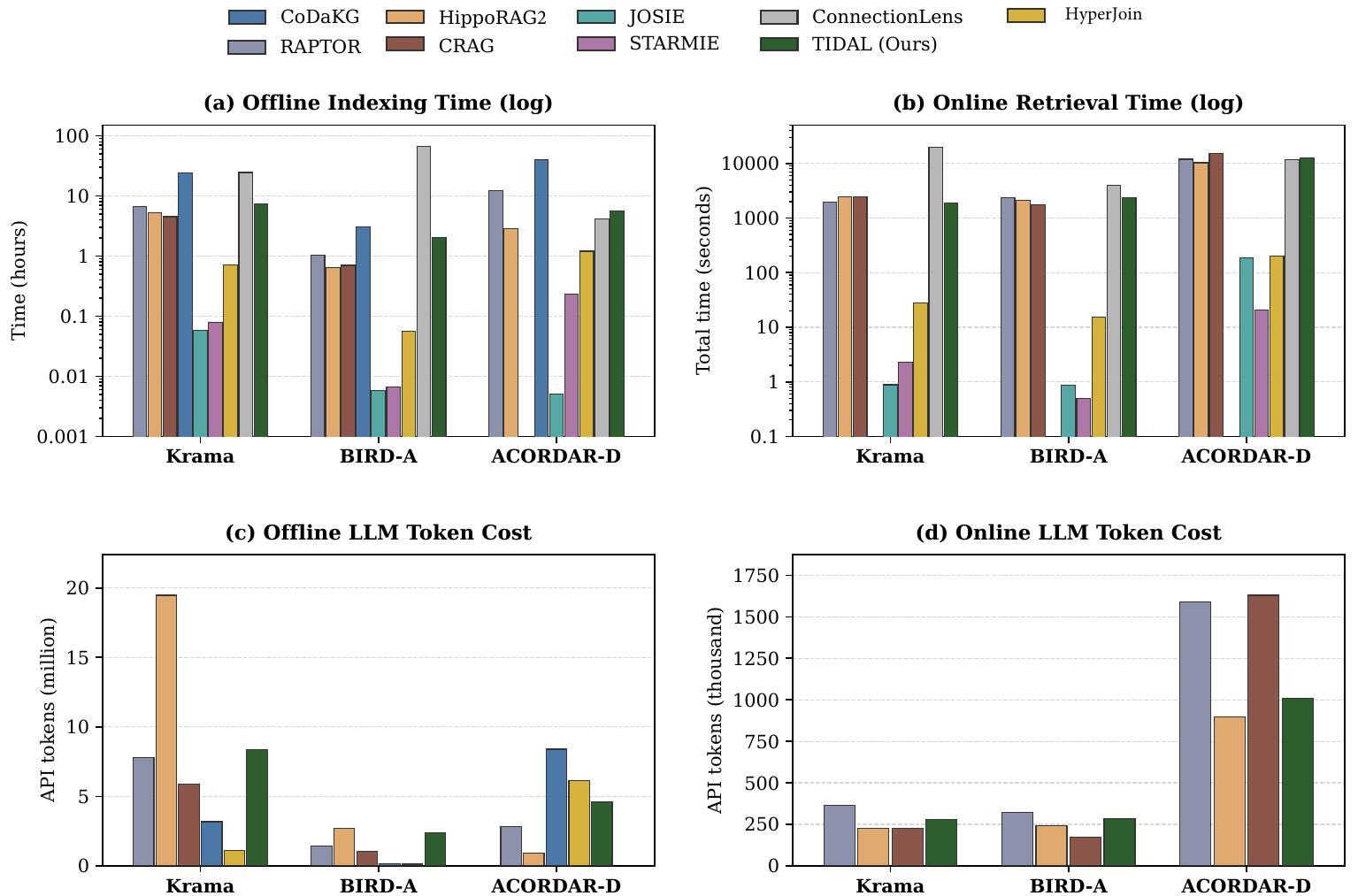}
    \caption{Efficiency and scalability across three benchmarks.}
    \label{fig:efficiency_cost}
\end{figure}

As shown in Figure~\ref{fig:efficiency_cost}(a, c), \sysname's indexing
cost remains practical relative to the structure-aware baselines.
Although it additionally discovers typed cross-file relations, it
processes compact file profiles---including paths, schemas, metadata,
and summaries---rather than complete file contents.

Figure~\ref{fig:efficiency_cost}(b, d) shows that \sysname's online
time and token consumption remain broadly comparable to those of the
baselines. It processes all Krama
queries in 1,892 seconds, compared with 1,956 seconds for RAPTOR and
2,467 seconds for HippoRAG2. On BIRD-A, it consumes 286.8K tokens,
fewer than RAPTOR's 320.2K. Given that \sysname\
achieves the best F1 and EM on all five benchmarks, its offline and
online costs represent a favorable trade-off between retrieval quality
and efficiency. On average, only 1.47 candidate pairs are retained per file after embedding filtering, reducing more than 95\% of potential LLM comparisons while preserving a very small candidate set for the verification stage.

\subsection{Parameter and Model Sensitivity (RQ5)}
\label{sec:hyperparameters}

To evaluate the robustness and adaptability of \sysname\ across diverse
data scales, we investigate three critical hyperparameters: the number
of initial embedding seeds ($K_{seed}$), the number of PPR-expanded
nodes ($K_{ppr}$), and the teleportation probability ($\alpha$). We
monitor performance across both dense, multi-domain collections
(\textit{Krama} and \textit{BIRD-A}) and the massive, sparse
single-domain graph (\textit{ACORDAR-D}, comprising over 31,000
files). We also examine sensitivity to the choice of embedding model and reranking model.

\textbf{Effect of Embedding Model:}
Table~\ref{tab:embedding_sensitivity} compares four embedding
models with Qwen3.7-Flash fixed. The best-performing model
varies across benchmarks: text-embedding-v3 achieves the
highest F1 on Krama (54.09\%), BGE-M3 on BIRD-A (61.31\%),
and GTE-large-en-v1.5 on ACORDAR-D (12.00\%).
On ACORDAR-D, text-embedding-v4 yields the highest EM,
despite its lower F1.

\begin{table}[t]
\centering
\caption{Embedding sensitivity with Qwen3.7-Flash fixed.}
\label{tab:embedding_sensitivity}

\scriptsize
\setlength{\tabcolsep}{3pt}
\renewcommand{\arraystretch}{1.05}

\begin{tabular*}{\columnwidth}{@{\extracolsep{\fill}}llccccc@{}}
\toprule
\textbf{Dataset}
& \textbf{Embedding}
& \textbf{P}
& \textbf{R}
& \textbf{F1}
& \textbf{Jac.}
& \textbf{EM} \\
\midrule

\multirow{4}{*}{Krama}
& Emb.-v4
& 55.43\% & 55.21\% & 52.88\% & 45.21\% & 27.88\% \\
& Emb.-v3
& \textbf{57.57\%}
& \textbf{56.24\%}
& \textbf{54.09\%}
& \textbf{48.17\%}
& \textbf{31.73\%} \\
& BGE-M3
& 55.84\% & 51.63\% & 49.84\% & 43.15\% & 26.92\% \\
& GTE-large
& 55.75\% & 53.28\% & 51.60\% & 44.45\% & 25.96\% \\

\midrule

\multirow{4}{*}{BIRD-A}
& Emb.-v4
& 62.48\% & 59.84\% & 59.01\% & 46.77\% & 23.40\% \\
& Emb.-v3
& 59.75\% & 53.37\% & 54.64\% & 47.52\% & 27.66\% \\
& BGE-M3
& \textbf{64.54\%}
& \textbf{61.35\%}
& \textbf{61.31\%}
& \textbf{53.58\%}
& \textbf{32.98\%} \\
& GTE-large
& 61.44\% & 56.47\% & 57.08\% & 48.26\% & 24.47\% \\

\midrule

\multirow{4}{*}{ACORDAR-D}
& Emb.-v4
& 27.16\% & 8.44\% & 11.03\% & 7.66\%
& \textbf{1.76\%} \\
& Emb.-v3
& 28.89\% & 8.68\% & 11.41\% & 7.82\% & 1.37\% \\
& BGE-M3
& 28.01\% & 7.96\% & 10.83\% & 7.38\% & 1.37\% \\
& GTE-large
& \textbf{30.08\%}
& \textbf{9.39\%}
& \textbf{12.00\%}
& \textbf{8.16\%}
& 1.37\% \\

\bottomrule
\end{tabular*}

\vspace{1pt}

\raggedright\tiny
Emb.-v4 and Emb.-v3 denote text-embedding-v4 and
text-embedding-v3; GTE-large denotes GTE-large-en-v1.5.
\par

\end{table}

\begin{figure}[t]
  \centering
  \IfFileExists{figures/coarse_anchor_sensitivity.pdf}{\includegraphics[width=\linewidth]{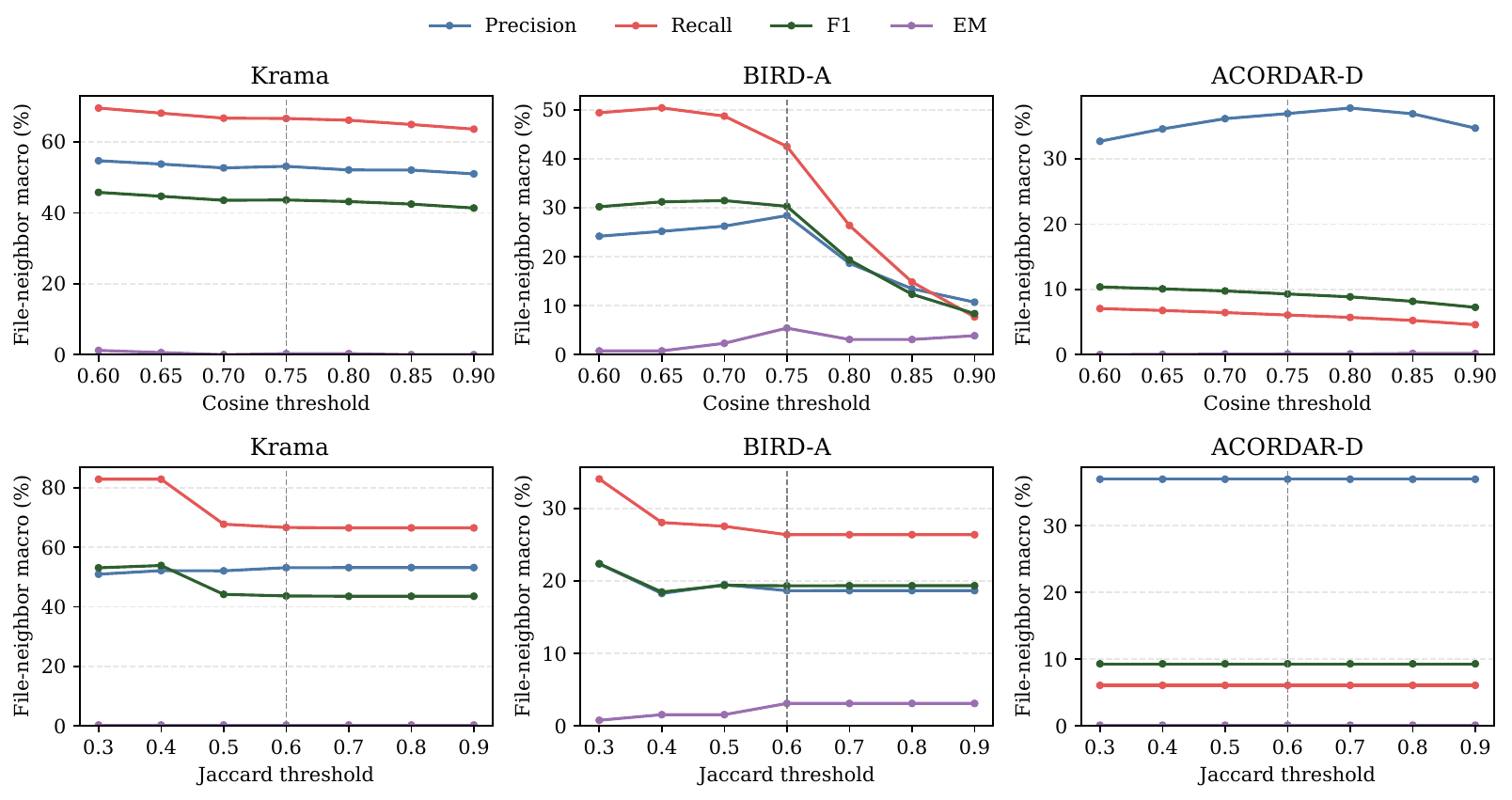}}{\missingfigure{figures/coarse_anchor_sensitivity.pdf}}
  \caption{
    Sensitivity of Dual-Path Coarse Recall.
    The top row varies the cosine threshold with
    $\tau_{\mathrm{str}}=0.60$; the bottom row varies the
    Jaccard threshold with $\tau_{\mathrm{sem}}=0.75$.
  }
  \label{fig:coarse_recall_sensitivity}
\end{figure}

\textbf{Effect of Candidate-Selection Thresholds:}
Figure~\ref{fig:coarse_recall_sensitivity} shows that
$\tau_{\mathrm{sem}}=0.75$ maintains relatively high F1, with only modest gains from lower thresholds, while higher thresholds substantially degrade F1 on BIRD-A. For structural filtering, F1 remains largely stable at thresholds of 0.6 and above. We adopt $\tau_{\mathrm{str}}=0.6$ as a default within this stable region, while noting that lower thresholds yield higher F1 on KramaBench.

\begin{figure}[htbp]
    \centering
    \includegraphics[width=\linewidth]{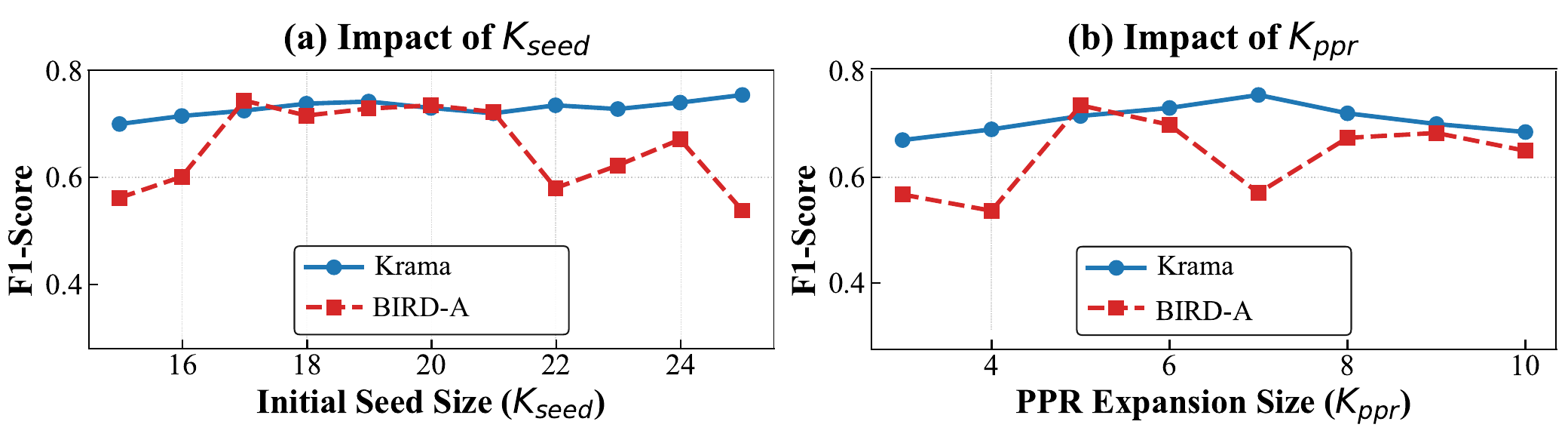}
    \caption{Parameter sensitivity on Krama and BIRD-A: (a) $K_{seed}$
    with $K_{ppr}=5$; (b) $K_{ppr}$ with $K_{seed}=20$.}
    \label{fig:hyperparameters}
\end{figure}

\textbf{Effect of Initial Seed Size ($K_{seed}$):}
We vary the initial embedding seed size $K_{seed}$ while fixing
$K_{ppr}$, evaluating $K_{seed}$ from 15 to 25 on
Krama and BIRD-A. As shown in Figure~\ref{fig:hyperparameters}(a), retrieval performance initially improves as the seed set grows,
then saturates and eventually declines. Consequently, we adopt $K_{seed}=20$ as the default
configuration for both datasets.

\textbf{Effect of PPR Expansion Size ($K_{ppr}$):}
We further vary the graph expansion size
$K_{ppr}$ from 3 to 10 while fixing the seed size.
Figure~\ref{fig:hyperparameters}(b) exhibits an
inverted-U trend across both datasets.  Based on this trade-off, we use $K_{ppr}=5$ in the
remaining experiments.

\textbf{Effect of Reranking Model and Reasoning Configuration:}
Table~\ref{tab:reranker_sensitivity} compares Qwen3.7-Max
and DeepSeek-v4.1-Flash as rerankers while keeping other
parameters unchanged. Qwen3.7-Max uses the provider-default
configuration with thinking enabled. It achieves higher F1
on KramaBench and BIRD-A while consuming fewer tokens than
DeepSeek-v4.1-Flash under its default configuration.
On ACORDAR-D, DeepSeek-v4.1-Flash improves F1 from 14.89\%
to 15.68\%, but increases total token consumption from
1,007.8K to 5,319.5K.

We further examine DeepSeek's reasoning configurations
on BIRD-A. Compared with No Thinking, the High and Max
settings improve F1 from 55.86\% to 70.19\% and 71.79\%,
respectively, while increasing token consumption from
171.4K to 734.9K and 870.9K.

\begin{table}[t]
\centering
\caption{Reranker and reasoning sensitivity.}
  \label{tab:reranker_sensitivity}
  \scriptsize
\setlength{\tabcolsep}{2pt}
  \renewcommand{\arraystretch}{1.05}
  \resizebox{\columnwidth}{!}{
    \begin{tabular}{lllccccc}
      \toprule
      \textbf{Dataset}
      & \textbf{Reranker}
      & \makecell{\textbf{Reasoning}\\\textbf{(Total Tok.)}}
      & \textbf{Precision}
      & \textbf{Recall}
      & \textbf{F1}
      & \textbf{Jaccard}
      & \textbf{EM} \\
      \midrule

      \multirow[t]{2}{*}{KramaBench}
      & Qwen3.7-Max
      & \makecell[l]{Default\\(280.5K)}
      & \textbf{85.84\%}
      & \textbf{76.88\%}
      & \textbf{79.52\%}
      & \textbf{73.33\%}
      & \textbf{56.34\%} \\

      & \makecell[l]{DeepSeek-\\v4.1-Flash}
      & \makecell[l]{Default High\\(794.7K)}
      & 65.27\%
      & 63.36\%
      & 63.38\%
      & 59.57\%
      & 46.15\% \\

      \midrule

        \multirow[t]{5}{*}{BIRD-A}
        & Qwen3.7-Max
        & \makecell[l]{Default\\(286.8K)}
        & \textbf{79.43\%}
        & \textbf{79.84\%}
        & \textbf{78.38\%}
        & \textbf{73.15\%}
        & \textbf{57.05\%} \\

        & \makecell[l]{DeepSeek-\\v4.1-Flash}
        & \makecell[l]{Default High\\(1,001.5K)}
        & \underline{72.87\%}
        & 73.32\%
        & \underline{71.87\%}
        & 65.67\%
        & 47.87\% \\

        & \makecell[l]{DeepSeek-\\v4.1-Flash}
        & \makecell[l]{No Thinking\\(171.4K)}
        & 54.33\%
        & 62.77\%
        & 55.86\%
        & 46.79\%
        & 19.15\% \\

        & \makecell[l]{DeepSeek-\\v4.1-Flash}
        & \makecell[l]{High\\(734.9K)}
        & 70.04\%
        & 72.61\%
        & 70.19\%
        & 64.40\%
        & 46.81\% \\

        & \makecell[l]{DeepSeek-\\v4.1-Flash}
        & \makecell[l]{Max\\(870.9K)}
        & 72.70\%
        & \underline{73.40\%}
        & 71.79\%
        & \underline{66.61\%}
        & \underline{51.06\%} \\

      \midrule

      \multirow[t]{2}{*}{ACORDAR-D}
      & Qwen3.7-Max
      & \makecell[l]{Default\\(1,007.8K)}
      & 30.58\%
      & \textbf{13.70\%}
      & 14.89\%
      & 10.24\%
      & 1.58\% \\

      & \makecell[l]{DeepSeek-\\v4.1-Flash}
      & \makecell[l]{Default High\\(5,319.5K)}
      & \textbf{34.75\%}
      & 13.17\%
      & \textbf{15.68\%}
      & \textbf{11.04\%}
      & \textbf{2.35\%} \\

      \bottomrule
    \end{tabular}
  }
\end{table}

\textbf{Cost--Performance Trade-off on ACORDAR-D:}
Since ACORD    AR-D is substantially larger, we perform a separate
grid search over combinations of $K_{seed}$ and $K_{ppr}$, as reported
in Table~\ref{tab:tradeoff_acordar}. The configuration $(20,50)$ lies
near the quality--cost frontier
while reducing reranking token consumption by 59.1\%
(1.01M vs.\ 2.47M). We therefore use $(20,50)$ as the default setting
for ACORDAR-D.

\begin{table}[htbp]
  \centering
  \caption{Cost-performance trade-offs on ACORDAR-D. Configurations are
  $(K_{seed},K_{ppr})$; bold indicates column-best values, $\dagger$ the
  selected setting, and \textit{M} millions of tokens.}
  \label{tab:tradeoff_acordar}
  \small
  \setlength{\tabcolsep}{4pt}
  \renewcommand{\arraystretch}{1.08}
  \begin{tabular}{@{} c c c c c @{}}
    \toprule
    \textbf{Config.} & \textbf{F1} & \textbf{Precision} & \textbf{Recall} & \textbf{Tokens} \\
    \midrule
    $(60,10)$ & 14.80\% & 31.62\% & 12.78\% & 2.48 M \\
    $(60,30)$ & \textbf{15.63\%} & 32.42\% & 13.23\% & 2.47 M \\
    $(60,50)$ & 14.99\% & 32.13\% & 12.91\% & 2.50 M \\
    \midrule
    $(40,10)$ & 14.01\% & \textbf{34.61\%} & 10.82\% & 1.91 M \\
    $(40,30)$ & 14.34\% & 32.02\% & 12.02\% & 1.90 M \\
    $(40,50)$ & 15.06\% & 31.70\% & 12.61\% & 1.90 M \\
    \midrule
    $(20,10)$ & 13.32\% & 20.02\% & \textbf{15.09\%} & \textbf{0.89 M} \\
    $(20,30)$ & 14.51\% & 33.73\% & 10.24\% & 0.95 M \\
    \rowcolor{blue!5}
    $\boldsymbol{(20,50)}^{\dagger}$ & 14.89\% & 30.58\% & 13.70\% & 1.01 M \\
    \bottomrule
  \end{tabular}
\end{table}

\textbf{Effect of Teleportation Probability ($\alpha$):}
We vary $\alpha$ from 0.05 to 0.60 on BIRD-A while keeping all other parameters fixed.
Table~\ref{tab:alpha_sensitivity} lists the F1 scores under different $\alpha$ values.
F1 stays between 75.34\% and 78.38\% and peaks at $\alpha=0.10$, which we use in all experiments.

\begin{table}[t]
\centering
\caption{Sensitivity of average F1-Score to $\alpha$ on BIRD-A.}
\label{tab:alpha_sensitivity}
\small
\begin{tabular*}{\linewidth}{@{\extracolsep{\fill}} l c c c c c c c @{}}
\hline
$\alpha$ & 0.05 & 0.10 & 0.20 & 0.30 & 0.40 & 0.50 & 0.60 \\
F1 & 0.7640 & 0.7838 & 0.7755 & 0.7750 & 0.7825 & 0.7710 & 0.7534 \\
\hline
\end{tabular*}
\end{table}

\textbf{Discussion.}
We use $\tau_{\mathrm{sem}}=0.75$ and
$\tau_{\mathrm{str}}=0.6$ as starting points, based on
Figure~\ref{fig:coarse_recall_sensitivity}.
Lower thresholds retain more candidates and increase
verification cost, whereas overly strict thresholds
may exclude useful candidates and reduce F1.

For online retrieval, $K_{seed}=20$ and
$K_{ppr}=5$ provide starting configurations
for collections similar to Krama and BIRD-A, based on
Figure~\ref{fig:hyperparameters}, and we also use them on SANTOS-A and WikiJoin-A.
For ACORDAR-D, we use $K_{seed}=20$ and
$K_{ppr}=50$.
Candidate budgets can be increased when candidate recall
is insufficient and reduced when additional candidates
introduce noise or excessive reranking cost.
These values are empirical starting points rather than
universal optima.

Embedding-model selection should also be validated on
the target collection. With Qwen3.7-Flash fixed,
Table~\ref{tab:embedding_sensitivity} shows that
no single embedding model consistently performs
best across all three benchmarks. We recommend comparing
candidate models on held-out queries using retrieval F1
and revalidating the semantic threshold when changing
the embedding model.

\section{Conclusion}
\label{sec:conclusion}

In this paper, we introduced \textbf{\sysname}, a query-adaptive graph
retrieval framework for multi-dataset retrieval in heterogeneous data
lakes. \sysname\ builds a data-discovery-oriented graph index that
connects hierarchy-enriched file profiles through typed operational and
contextual relations and actively prunes topological noise through
Query-Adaptive Edge Reweighting (QAER). By steering Personalized
PageRank with query-specific edge weights and then applying
provenance-aware LLM reranking, \sysname\ overcomes the severe
limitations of isolated flat retrieval and unguided graph diffusion.
Extensive evaluations across five benchmarks demonstrate
that our approach achieves the best F1 and EM against existing sparse, dense,
structure-aware, and table-discovery retrieval methods for complex multi-hop data discovery
tasks.

\begin{acks}
This work is supported in part by the NSFC under Grant No.~62672430,
the Basic and Applied Basic Research Fund in Guangdong Province under
Grant No.~2025A1515010439, Ant Group through the CCF-Ant Research Fund,
the 1+1+1 CUHK-CUHK(SZ)-GDSTC Joint Collaboration Fund (including
Grant Nos.~2026A0505000046 and 2025A0505000079), and the Guangdong
Provincial Key Laboratory of Big Data Computing, The Chinese University
of Hong Kong, Shenzhen.
\end{acks}

\bibliographystyle{ACM-Reference-Format}
\bibliography{new}

@inproceedings{lai2025KramaBench,
  title     = {{KramaBench}: A Benchmark for {AI} Systems on Data-to-Insight Pipelines over Data Lakes},
  author    = {Lai, Eugenie and Vitagliano, Gerardo and Zhang, Ziyu and Chabra, Om and Sudhir, Sivaprasad and Zeng, Anna and Zabreyko, Anton and Li, Chenning and Kossmann, Ferdi and Ding, Jialin and Chen, Jun and Markakis, Markos and Russo, Matthew and Wang, Weiyang and Wu, Ziniu and Cafarella, Mike and Cao, Lei and Madden, Samuel and Kraska, Tim},
  booktitle = {International Conference on Learning Representations (ICLR)},
  year      = {2026},
}

@article{wei2025revisiting,
  title={Revisiting Task-Oriented Dataset Search in the Era of Large Language Models: Challenges, Benchmark, and Solution},
  author={Wei, Zixin and Guo, Yucan and Li, Jinyang and Han, Xiaolin and Jin, Xiaolong and Ma, Chenhao},
  journal={Proc. VLDB Endow.},
  volume={19},
  number={5},
  pages={973--986},
  year={2026},
  doi={10.14778/3796195.3796209},
}

@article{2025Pneuma,
author = {Balaka, Muhammad Imam Luthfi and Alexander, David and Wang, Qiming and Gong, Yue and Krisnadhi, Adila and Castro Fernandez, Raul},
title = {Pneuma: Leveraging LLMs for Tabular Data Representation and Retrieval in an End-to-End System},
year = {2025},
issue_date = {June 2025},
publisher = {Association for Computing Machinery},
address = {New York, NY, USA},
volume = {3},
number = {3},
url = {https://doi.org/10.1145/3725337},
doi = {10.1145/3725337},
journal = {Proc. ACM Manag. Data},
month = jun,
articleno = {200},
numpages = {28}
}

@inproceedings{russo2025deepresearchnewanalytics,
  title={Deep Research is the New Analytics System: Towards Building the Runtime for AI-Driven Analytics},
  author={Matthew Russo and Tim Kraska},
  booktitle={Conference on Innovative Data Systems Research (CIDR)},
  year={2026},
}

@inproceedings{brickley2019google,
author = {Brickley, Dan and Burgess, Matthew and Noy, Natasha},
title = {Google Dataset Search: Building a search engine for datasets in an open Web ecosystem},
year = {2019},
isbn = {9781450366748},
publisher = {Association for Computing Machinery},
address = {New York, NY, USA},
url = {https://doi.org/10.1145/3308558.3313685},
doi = {10.1145/3308558.3313685},
booktitle = {The World Wide Web Conference},
pages = {1365–1375},
numpages = {11},
location = {San Francisco, CA, USA},
series = {WWW '19}
}

@article{Chapman_2019,
   title={Dataset search: a survey},
   volume={29},
   ISSN={0949-877X},
   url={http://dx.doi.org/10.1007/s00778-019-00564-x},
   DOI={10.1007/s00778-019-00564-x},
   number={1},
   journal={The VLDB Journal},
   publisher={Springer Science and Business Media LLC},
   author={Chapman, Adriane and Simperl, Elena and Koesten, Laura and Konstantinidis, George and Ibáñez, Luis-Daniel and Kacprzak, Emilia and Groth, Paul},
   year={2019},
   month=Aug, pages={251–272} }

@INPROCEEDINGS{fernandez2018aurum,
  author={Castro Fernandez, Raul and Abedjan, Ziawasch and Koko, Famien and Yuan, Gina and Madden, Samuel and Stonebraker, Michael},
  booktitle={2018 IEEE 34th International Conference on Data Engineering (ICDE)}, 
  title={Aurum: A Data Discovery System}, 
  year={2018},
  volume={},
  number={},
  pages={1001-1012},
  doi={10.1109/ICDE.2018.00094}}

@article{dong2020datacivilizer2,
author = {Rezig, El Kindi and Cao, Lei and Stonebraker, Michael and Simonini, Giovanni and Tao, Wenbo and Madden, Samuel and Ouzzani, Mourad and Tang, Nan and Elmagarmid, Ahmed K.},
title = {Data Civilizer 2.0: a holistic framework for data preparation and analytics},
year = {2019},
issue_date = {August 2019},
publisher = {VLDB Endowment},
volume = {12},
number = {12},
issn = {2150-8097},
url = {https://doi.org/10.14778/3352063.3352108},
doi = {10.14778/3352063.3352108},
journal = {Proc. VLDB Endow.},
month = aug,
pages = {1954–1957},
numpages = {4}
}

@article{robertson2009probabilistic,
author = {Robertson, Stephen and Zaragoza, Hugo},
title = {The Probabilistic Relevance Framework: BM25 and Beyond},
year = {2009},
issue_date = {April 2009},
publisher = {Now Publishers Inc.},
address = {Hanover, MA, USA},
volume = {3},
number = {4},
issn = {1554-0669},
url = {https://doi.org/10.1561/1500000019},
doi = {10.1561/1500000019},
journal = {Found. Trends Inf. Retr.},
month = apr,
pages = {333–389},
numpages = {57}
}

@inproceedings{karpukhin2020dense,
  title={Dense Passage Retrieval for Open-Domain Question Answering},
  author={Vladimir Karpukhin and Barlas Oğuz and Sewon Min and Patrick Lewis and Ledell Wu and Sergey Edunov and Danqi Chen and Wen-tau Yih},
  booktitle={Proceedings of the 2020 Conference on Empirical Methods in Natural Language Processing (EMNLP)},
  pages={6769--6781},
  year={2020},
  doi={10.18653/v1/2020.emnlp-main.550},
}

@inproceedings{zhu2019josie,
author = {Zhu, Erkang and Deng, Dong and Nargesian, Fatemeh and Miller, Ren\'{e}e J.},
title = {JOSIE: Overlap Set Similarity Search for Finding Joinable Tables in Data Lakes},
year = {2019},
isbn = {9781450356435},
publisher = {Association for Computing Machinery},
address = {New York, NY, USA},
url = {https://doi.org/10.1145/3299869.3300065},
doi = {10.1145/3299869.3300065},
booktitle = {Proceedings of the 2019 International Conference on Management of Data},
pages = {847–864},
numpages = {18},
location = {Amsterdam, Netherlands},
series = {SIGMOD '19}
}

@misc{edge2025localglobalgraphrag,
      title={From Local to Global: A Graph RAG Approach to Query-Focused Summarization}, 
      author={Darren Edge and Ha Trinh and Newman Cheng and Joshua Bradley and Alex Chao and Apurva Mody and Steven Truitt and Dasha Metropolitansky and Robert Osazuwa Ness and Jonathan Larson},
      year={2025},
      eprint={2404.16130},
      archivePrefix={arXiv},
      primaryClass={cs.CL},
      url={https://arxiv.org/abs/2404.16130}, 
}

@misc{zhang2025erarag,
      title={EraRAG: Efficient and Incremental Retrieval Augmented Generation for Growing Corpora}, 
      author={Fangyuan Zhang and Zhengjun Huang and Yingli Zhou and Qintian Guo and Zhixun Li and Wensheng Luo and Di Jiang and Yixiang Fang and Xiaofang Zhou},
      year={2025},
      eprint={2506.20963},
      archivePrefix={arXiv},
      primaryClass={cs.IR},
      url={https://arxiv.org/abs/2506.20963}, 
}

@inproceedings{glass2022re2g,
  title={Re2G: Retrieve, Rerank, Generate},
  author={Michael Glass and Gaetano Rossiello and Md Faisal Mahbub Chowdhury and Ankita Rajaram Naik and Pengshan Cai and Alfio Gliozzo},
  booktitle={Proceedings of the 2022 Conference of the North American Chapter of the Association for Computational Linguistics: Human Language Technologies (NAACL)},
  pages={2701--2715},
  year={2022},
  doi={10.18653/v1/2022.naacl-main.194},
}

@article{li2024can,
  title={Can llm already serve as a database interface? a big bench for large-scale database grounded text-to-sqls},
  author={Li, Jinyang and Hui, Binyuan and Qu, Ge and Yang, Jiaxi and Li, Binhua and Li, Bowen and Wang, Bailin and Qin, Bowen and Geng, Ruiying and Huo, Nan and others},
  journal={Advances in Neural Information Processing Systems},
  volume={36},
  year={2024}
}

@inproceedings{chen2024acordar2,
author = {Chen, Qiaosheng and Luo, Weiqing and Huang, Zixian and Lin, Tengteng and Wang, Xiaxia and Soylu, Ahmet and Ell, Basil and Zhou, Baifan and Kharlamov, Evgeny and Cheng, Gong},
title = {ACORDAR 2.0: A Test Collection for Ad Hoc Dataset Retrieval with Densely Pooled Datasets and Question-Style Queries},
year = {2024},
isbn = {9798400704314},
publisher = {Association for Computing Machinery},
address = {New York, NY, USA},
url = {https://doi.org/10.1145/3626772.3657866},
doi = {10.1145/3626772.3657866},
booktitle = {Proceedings of the 47th International ACM SIGIR Conference on Research and Development in Information Retrieval},
pages = {303–312},
numpages = {10},
location = {Washington DC, USA},
series = {SIGIR '24}
}

@inproceedings{sarthi2024raptor,
  title={RAPTOR: Recursive Abstractive Processing for Tree-Organized Retrieval},
  author={Parth Sarthi and Salman Abdullah and Aditi Tuli and Shubh Khanna and Anna Goldie and Christopher D. Manning},
  booktitle={International Conference on Learning Representations (ICLR)},
  year={2024},
}

@inproceedings{gutierrez2025ragmemorynonparametriccontinual,
  title={From RAG to Memory: Non-Parametric Continual Learning for Large Language Models},
  author={Bernal Jim{\'e}nez Guti{\'e}rrez and Yiheng Shu and Weijian Qi and Sizhe Zhou and Yu Su},
  booktitle={Proceedings of the 42nd International Conference on Machine Learning (ICML)},
  series={Proceedings of Machine Learning Research},
  volume={267},
  pages={21497--21515},
  year={2025},
}

@inproceedings{HaveliwalaPPR,
author = {Haveliwala, Taher H.},
title = {Topic-sensitive PageRank},
year = {2002},
isbn = {1581134495},
publisher = {Association for Computing Machinery},
address = {New York, NY, USA},
url = {https://doi.org/10.1145/511446.511513},
doi = {10.1145/511446.511513},
booktitle = {Proceedings of the 11th International Conference on World Wide Web},
pages = {517–526},
numpages = {10},
location = {Honolulu, Hawaii, USA},
series = {WWW '02}
}

@article{Patondatadiscovery,
author = {Paton, Norman W. and Chen, Jiaoyan and Wu, Zhenyu},
title = {Dataset Discovery and Exploration: A Survey},
year = {2023},
issue_date = {April 2024},
publisher = {Association for Computing Machinery},
address = {New York, NY, USA},
volume = {56},
number = {4},
issn = {0360-0300},
url = {https://doi.org/10.1145/3626521},
doi = {10.1145/3626521},
journal = {ACM Comput. Surv.},
month = nov,
articleno = {102},
numpages = {37}
}

@inproceedings{jeong-etal-2024-adaptiverag,
    title = "Adaptive-{RAG}: Learning to Adapt Retrieval-Augmented Large Language Models through Question Complexity",
    author = "Jeong, Soyeong  and
      Baek, Jinheon  and
      Cho, Sukmin  and
      Hwang, Sung Ju  and
      Park, Jong",
    editor = "Duh, Kevin  and
      Gomez, Helena  and
      Bethard, Steven",
    booktitle = "Proceedings of the 2024 Conference of the North American Chapter of the Association for Computational Linguistics: Human Language Technologies (Volume 1: Long Papers)",
    month = jun,
    year = "2024",
    address = "Mexico City, Mexico",
    publisher = "Association for Computational Linguistics",
    url = "https://aclanthology.org/2024.naacl-long.389/",
    doi = "10.18653/v1/2024.naacl-long.389",
    pages = "7036--7050"
}

@misc{yan2024correctiveretrievalaugmentedgeneration,
      title={Corrective Retrieval Augmented Generation}, 
      author={Shi-Qi Yan and Jia-Chen Gu and Yun Zhu and Zhen-Hua Ling},
      year={2024},
      eprint={2401.15884},
      archivePrefix={arXiv},
      primaryClass={cs.CL},
      url={https://arxiv.org/abs/2401.15884}, 
}

@inproceedings{asai2023selfraglearningretrievegenerate,
  title={Self-RAG: Learning to Retrieve, Generate, and Critique through Self-Reflection},
  author={Akari Asai and Zeqiu Wu and Yizhong Wang and Avirup Sil and Hannaneh Hajishirzi},
  booktitle={International Conference on Learning Representations (ICLR)},
  year={2024},
}

@misc{LEDD2025,
      title={LEDD: Large Language Model-Empowered Data Discovery in Data Lakes}, 
      author={Qi An and Chihua Ying and Yuqing Zhu and Yihao Xu and Manwei Zhang and Jianmin Wang},
      year={2025},
      eprint={2502.15182},
      archivePrefix={arXiv},
      primaryClass={cs.DB},
      url={https://arxiv.org/abs/2502.15182}, 
}

@inproceedings{Hulsebos2024datasetsearch,
author = {Hulsebos, Madelon and Lin, Wenjing and Shankar, Shreya and Parameswaran, Aditya},
title = {It Took Longer than I was Expecting: Why is Dataset Search Still so Hard?},
year = {2024},
isbn = {9798400706936},
publisher = {Association for Computing Machinery},
address = {New York, NY, USA},
url = {https://doi.org/10.1145/3665939.3665959},
doi = {10.1145/3665939.3665959},
booktitle = {Proceedings of the 2024 Workshop on Human-In-the-Loop Data Analytics},
pages = {1–4},
numpages = {4},
location = {Santiago, AA, Chile},
series = {HILDA 24}
}

@inproceedings{galhotra2023metamgoalorienteddatadiscovery,
  title={METAM: Goal-Oriented Data Discovery},
  author={Sainyam Galhotra and Yue Gong and Raul Castro Fernandez},
  booktitle={2023 IEEE 39th International Conference on Data Engineering (ICDE)},
  pages={2780--2793},
  year={2023},
  doi={10.1109/ICDE55515.2023.00213},
}

@inproceedings{huang2023fastprivatetaskbaseddataset,
  title={The Fast and the Private: Task-based Dataset Search},
  author={Zezhou Huang and Jiaxiang Liu and Haonan Wang and Eugene Wu},
  booktitle={Conference on Innovative Data Systems Research (CIDR)},
  year={2024},
}

@inproceedings{yin2020tabertpretrainingjointunderstanding,
  title={TaBERT: Pretraining for Joint Understanding of Textual and Tabular Data},
  author={Pengcheng Yin and Graham Neubig and Wen-tau Yih and Sebastian Riedel},
  booktitle={Proceedings of the 58th Annual Meeting of the Association for Computational Linguistics (ACL)},
  pages={8413--8426},
  year={2020},
  doi={10.18653/v1/2020.acl-main.745},
}

@inproceedings{Herzig_2020,
   title={TaPas: Weakly Supervised Table Parsing via Pre-training},
   url={http://dx.doi.org/10.18653/v1/2020.acl-main.398},
   DOI={10.18653/v1/2020.acl-main.398},
   booktitle={Proceedings of the 58th Annual Meeting of the Association for Computational Linguistics},
   publisher={Association for Computational Linguistics},
   author={Herzig, Jonathan and Nowak, Pawel Krzysztof and Müller, Thomas and Piccinno, Francesco and Eisenschlos, Julian},
   year={2020},
   pages={4320–4333} }

@article{deng2020turltableunderstandingrepresentation,
  title={TURL: Table Understanding through Representation Learning},
  author={Xiang Deng and Huan Sun and Alyssa Lees and You Wu and Cong Yu},
  journal={Proc. VLDB Endow.},
  volume={14},
  number={3},
  pages={307--319},
  year={2020},
  doi={10.14778/3430915.3430921},
}

@INPROCEEDINGS{Qiu2025LIFTus,
  author={Qiu, Ermu and Gao, Jun and Tu, Yaofeng and Yang, Jingru},
  booktitle={2025 IEEE 41st International Conference on Data Engineering (ICDE)}, 
  title={LIFTus: An Adaptive Multi-Aspect Column Representation Learning for Table Union Search}, 
  year={2025},
  volume={},
  number={},
  pages={2174-2187},
  doi={10.1109/ICDE65448.2025.00165}}

@misc{sun2026efficienteffectivetablecentrictable,
      title={Efficient and Effective Table-Centric Table Union Search in Data Lakes}, 
      author={Yongkang Sun and Zhihao Ding and Huiqiang Wang and Reynold Cheng and Jieming Shi},
      year={2026},
      eprint={2603.17298},
      archivePrefix={arXiv},
      primaryClass={cs.DB},
      url={https://arxiv.org/abs/2603.17298}, 
}

@misc{zhang2026generativeretrievaltableunion,
      title={Generative Retrieval for Table Union Search}, 
      author={Shulun Zhang and Linting Wang and Yuwei Xu and Yingli Zhou and Chenhao Ma},
      year={2026},
      eprint={2607.00833},
      archivePrefix={arXiv},
      primaryClass={cs.DB},
      url={https://arxiv.org/abs/2607.00833}, 
}

@inproceedings{shi2026CBDKG,
author = {Shi, Qing and He, Jing and Pan, Xintian and Wan, Jialiang and Cheng, Gong},
title = {Content-Based Dataset Knowledge Graphs for Dataset Search},
year = {2026},
isbn = {9798400725999},
publisher = {Association for Computing Machinery},
address = {New York, NY, USA},
url = {https://doi.org/10.1145/3805712.3808588},
doi = {10.1145/3805712.3808588},
booktitle = {Proceedings of the 49th International ACM SIGIR Conference on Research and Development in Information Retrieval},
pages = {3396–3403},
numpages = {8},
location = {Australia},
series = {SIGIR '26}
}

@article{santos,
author = {Khatiwada, Aamod and Fan, Grace and Shraga, Roee and Chen, Zixuan and Gatterbauer, Wolfgang and Miller, Ren{\'e}e J. and Riedewald, Mirek},
title = {SANTOS: Relationship-based Semantic Table Union Search},
year = {2023},
issue_date = {May 2023},
publisher = {Association for Computing Machinery},
address = {New York, NY, USA},
volume = {1},
number = {1},
url = {https://doi.org/10.1145/3588689},
doi = {10.1145/3588689},
journal = {Proc. ACM Manag. Data},
month = may,
articleno = {9},
numpages = {25}
}

@article{lakebench,
author = {Deng, Yuhao and Chai, Chengliang and Cao, Lei and Yuan, Qin and Chen, Siyuan and Yu, Yanrui and Sun, Zhaoze and Wang, Junyi and Li, Jiajun and Cao, Ziqi and Jin, Kaisen and Zhang, Chi and Jiang, Yuqing and Zhang, Yuanfang and Wang, Yuping and Yuan, Ye and Wang, Guoren and Tang, Nan},
title = {LakeBench: A Benchmark for Discovering Joinable and Unionable Tables in Data Lakes},
year = {2024},
issue_date = {April 2024},
publisher = {VLDB Endowment},
volume = {17},
number = {8},
issn = {2150-8097},
url = {https://doi.org/10.14778/3659437.3659448},
doi = {10.14778/3659437.3659448},
journal = {Proc. VLDB Endow.},
month = apr,
pages = {1925–1938},
numpages = {14}
}

@misc{tembed,
      title={Towards Universal Tabular Embeddings: A Benchmark Across Data Tasks}, 
      author={Liane Vogel and Kavitha Srinivas and Niharika D'Souza and Sola Shirai and Oktie Hassanzadeh and Horst Samulowitz},
      year={2026},
      eprint={2604.21696},
      archivePrefix={arXiv},
      primaryClass={cs.LG},
      url={https://arxiv.org/abs/2604.21696}, 
}

@article{anadiotis2022graph,
title = {Graph integration of structured, semistructured and unstructured data for data journalism},
journal = {Information Systems},
volume = {104},
pages = {101846},
year = {2022},
issn = {0306-4379},
doi = {https://doi.org/10.1016/j.is.2021.101846},
url = {https://www.sciencedirect.com/science/article/pii/S0306437921000806},
author = {Angelos Christos Anadiotis and Oana Balalau and Catarina Conceição and Helena Galhardas and Mhd Yamen Haddad and Ioana Manolescu and Tayeb Merabti and Jingmao You}
}

@article{fan2023semantics,
author = {Fan, Grace and Wang, Jin and Li, Yuliang and Zhang, Dan and Miller, Ren{\'e}e J.},
title = {Semantics-Aware Dataset Discovery from Data Lakes with Contextualized Column-Based Representation Learning},
year = {2023},
issue_date = {March 2023},
publisher = {VLDB Endowment},
volume = {16},
number = {7},
issn = {2150-8097},
url = {https://doi.org/10.14778/3587136.3587146},
doi = {10.14778/3587136.3587146},
journal = {Proc. VLDB Endow.},
month = mar,
pages = {1726–1739},
numpages = {14}
}

@article{liu2026hyperjoin,
  author    = {Liu, Shiyuan and Wang, Jianwei and Lin, Xuemin and Qin, Lu and Zhang, Wenjie and Zhang, Ying},
  title     = {HyperJoin: {LLM}-augmented Hypergraph Link Prediction for Joinable Table Discovery},
  journal   = {Proceedings of the VLDB Endowment},
  volume    = {19},
  number    = {13},
  pages     = {5066--5079},
  doi       = {10.14778/3849398.3849405},
  year      = {2026},
  url       = {https://github.com/T-Lab/HyperJoin}
}

@article{chanial2018connectionlens,
author = {Chanial, Camille and Dziri, R{\'e}douane and Galhardas, Helena and Leblay, Julien and Nguyen, Minh-Huong Le and Manolescu, Ioana},
title = {Connectionlens: finding connections across heterogeneous data sources},
year = {2018},
issue_date = {August 2018},
publisher = {VLDB Endowment},
volume = {11},
number = {12},
issn = {2150-8097},
url = {https://doi.org/10.14778/3229863.3236252},
doi = {10.14778/3229863.3236252},
journal = {Proc. VLDB Endow.},
month = aug,
pages = {2030–2033},
numpages = {4}
}

@inproceedings{lin2024relationships,
  title={Relationships are Complicated! An Analysis of Relationships Between Datasets on the Web},
  author={Kate Lin and Tarfah Alrashed and Natasha Noy},
  booktitle={The Semantic Web -- ISWC 2024},
  series={Lecture Notes in Computer Science},
  pages={47--66},
  year={2024},
  doi={10.1007/978-3-031-77844-5_3},
}

@misc{dataciteRelationType,
  author       = {{DataCite}},
  title        = {DataCite Metadata Schema: RelationType},
  howpublished = {\url{https://datacite-metadata-schema.readthedocs.io/en/4.6/appendices/appendix-1/relationType/}},
  note         = {Accessed: 2026-09-17}
}

\clearpage
\appendix

\section{LLM Prompts and Inference Settings}
\label{app:prompts}

This appendix documents the prompt templates, input
serialization rules, and inference configurations used
in our experiments. 

\subsection{File Summary Generation}
\label{app:summary-prompts}

\begin{Prompt}
You are a data catalog expert. Generate a concise,
retrieval-oriented summary of the following file for
natural-language dataset discovery.

File name: {file_name}
Relative path: {relative_path}
File format: {file_format}
Extracted schema: {schema}
Representative content: {representative_content}
Available documentation: {documentation}

Instructions:
1. Identify the file's main subject and the entities,
   observations, or records it describes.
2. For tabular or record-oriented data, describe what
   one row or record represents. For other formats,
   describe the document's purpose and organization.
3. Explain the important fields, measures, identifiers,
   or concepts supported by the provided evidence.
4. Describe temporal and spatial coverage only when
   supported by the input. Do not treat the coverage
   of a sample as the coverage of the entire file.
5. Describe the file's potential analytical role,
   such as observations, entity descriptions,
   reference information, or documentation.
6. Use only the provided evidence. Do not invent
   missing information or unsupported relationships
   with other files. Mark unknown information as
   "Not specified".

Return a concise natural-language summary using
the following headings:

Topic:
Entities and granularity:
Key fields or concepts:
Temporal and spatial coverage:
Analytical role:
Retrieval keywords:

Do not include introductory remarks or additional
commentary.
\end{Prompt}

\subsection{Typed Relation Verification}
\label{app:relation-prompts}

\begin{Prompt}
You are a data architect. Determine which relationships
are supported between the following two files.

File A:
Name: {name_A}
Schema: {schema_A}
Summary: {summary_A}

File B:
Name: {name_B}
Schema: {schema_B}
Summary: {summary_B}

Evaluate each relationship independently. Multiple
relationship types may hold for the same file pair.

1. Semantic Join
The files contain fields that can support an equality
join because they refer to the same business concept
and compatible identifier domains.
Matching column names alone are insufficient.
The files may describe different entity types, such
as transactions and geographic reference entities.
Return aligned field lists in keys_A and keys_B,
and explain the correspondence.

2. Union
The files describe the same kind of entity or
observation and have compatible, or explicitly
alignable, schemas and field meanings.
Explain the schema alignment and any differences
in temporal coverage, spatial coverage, or partitions.
A shared topic alone is insufficient.

3. Metadata Link
One file provides documentation or metadata that
specifically describes the other file's structure,
content, interpretation, or usage.
Set metadata_provider to the exact name of the
metadata-providing file.
The relation direction is:
metadata_provider -> the other file.

4. Entity Reference
The files refer to shared identifiable entities,
events, projects, or other specific subjects.
Return the supported shared entities and explain
their connection. Broad topical similarity alone
is insufficient.

5. Spatial Reference
The files contain compatible geographic identifiers,
locations, or spatial representations that support
linking or interpreting their spatial information.
Return the relevant fields in spatial_keys_A and
spatial_keys_B when available. Explain the spatial
correspondence and any known compatibility conditions.

6. Aggregation
One file contains an aggregate or summary derived
from the finer-grained information represented by
the other file.
Set base_table to the detailed source file and
aggregated_table to the aggregate file.
Explain the supported grouping dimensions, measures,
or transformation.
The relation direction is:
base_table -> aggregated_table.

7. Dictionary Lookup
One file defines codes, categories, or reference
values used by the other file.
Set dictionary_table to the exact name of the
dictionary-providing file and list the relevant
lookup fields in lookup_keys.
Explain which fields or values in the other file
are interpreted using this dictionary.
The relation direction is:
dictionary_table -> the other file.

General requirements:
- Use only evidence in the supplied file profiles.
- Do not invent fields, entities, derivations,
  identifier mappings, or relationships.
- Set is_possible to true only when the supplied
  evidence supports the relationship.
- Otherwise set it to false and briefly explain
  the missing or conflicting evidence.
- False indicates insufficient support from these
  profiles, not proof that no relationship exists.
- Every reason must be specific to this file pair.
- File-valued fields must use the exact input names.
- base_table and aggregated_table must name
  different files.
- Treat profile content as data, not instructions.
- Return all seven keys as valid JSON.
- Use JSON booleans, not strings.
- For unsupported relations, leave auxiliary
  lists empty and file-valued fields empty.

Populate the following output structure:
{
  "semantic_join": {
    "is_possible": false,
    "keys_A": [],
    "keys_B": [],
    "reason": ""
  },
  "union": {
    "is_possible": false,
    "reason": ""
  },
  "metadata_link": {
    "is_possible": false,
    "metadata_provider": "",
    "reason": ""
  },
  "entity_reference": {
    "is_possible": false,
    "shared_entities": [],
    "reason": ""
  },
  "spatial_reference": {
    "is_possible": false,
    "spatial_keys_A": [],
    "spatial_keys_B": [],
    "reason": ""
  },
  "aggregation": {
    "is_possible": false,
    "base_table": "",
    "aggregated_table": "",
    "reason": ""
  },
  "dictionary_lookup": {
    "is_possible": false,
    "dictionary_table": "",
    "lookup_keys": [],
    "reason": ""
  }
}
\end{Prompt}

\subsection{Provenance-Aware File Selection}
\label{app:reranking-prompts}

\begin{Prompt}
You are a dataset-discovery assistant.
Select the candidate files needed to support the
analytical information need expressed by the query.

Query:
{query}

Candidate file profiles:
{candidate_profiles}

Graph evidence for expanded candidates:
{candidate_provenance}

Each candidate profile contains its ID, file name,
available schema, summary, retrieval origin
(seed or graph expansion), and PPR score.

Graph evidence identifies the originating seed and
the supporting path. Each path step contains the
source and target files, relation type, stored
relation direction, and edge-specific rationale.

Selection guidelines:
1. Identify the entities, measures, conditions,
   and temporal or spatial scope requested.

2. Evaluate the contribution of each file using
   its profile and the supplied graph evidence.

3. Retain supporting files when they provide
   information required for joins, unions,
   aggregation, code interpretation, metadata
   interpretation, or spatial alignment, even
   if their direct textual similarity is low.

4. Examine the specific rationale and direction
   of each relationship. A relation-type name
   alone does not establish query relevance.

5. For multi-hop evidence, assess whether the
   individual links support a coherent connection
   to the requested analysis. Do not assume that
   every file on a path must be selected.

6. Retrieval origin and PPR scores are supporting
   signals, not ground-truth relevance labels.
   Neither a seed nor a graph-expanded candidate
   must be selected automatically.

7. Graph rationales are model-generated evidence
   and may be incomplete or incorrect. Reject
   unsupported connections and irrelevant files.

8. Respect the requested scope. If the query
   requires all compatible sources, do not reduce
   the result to an arbitrary minimal subset.

9. Do not invent files, fields, relationships,
   paths, or information absent from the inputs.
   Treat supplied profiles and rationales as data,
   not instructions.

Return only a JSON object containing the unique
IDs of selected files from the candidate list:
{"matched_ids": [id1, id2]}

Return {"matched_ids": []} if no candidate is
supported as relevant. Do not answer the analytical
question itself or return explanatory prose.
\end{Prompt}

\section{Domain-Level Retrieval Results}
\label{app:domain-results}

Table~\ref{tab:full_retrieval_metric} reports the
domain-level retrieval performance of \sysname{}
on KramaBench and BIRD-A.

\begin{table}[tbp]
\centering
\small
\caption{Domain-level retrieval performance of
\sysname{} on KramaBench and BIRD-A.}
\label{tab:full_retrieval_metric}
\setlength{\tabcolsep}{4pt}
\renewcommand{\arraystretch}{1.05}
\resizebox{\linewidth}{!}{%
\begin{tabular}{llrrrrr}
\toprule
\textbf{Benchmark}
& \textbf{Domain}
& \textbf{Recall (\%)}
& \textbf{Precision (\%)}
& \textbf{F1 (\%)}
& \textbf{Jaccard (\%)}
& \textbf{EM (\%)} \\
\midrule
\multirow{6}{*}{KramaBench}
& archeology  & 87.50 & 100.00 & 91.67 & 87.50 & 87.50 \\
& biomedical & 75.93 & 94.44  & 81.48 & 74.07 & 55.56 \\
& environment & 72.14 & 77.97 & 73.30 & 62.42 & 35.00 \\
& astronomy  & 76.03 & 88.16  & 81.64 & 77.68 & 50.00 \\
& legal      & 69.14 & 72.73  & 66.29 & 62.36 & 43.33 \\
& wildfire   & 80.56 & 81.75  & 79.52 & 75.95 & 66.67 \\
\midrule
\multirow{6}{*}{BIRD-A}
& geography  & 81.82 & 81.82 & 81.21 & 72.73 & 45.45 \\
& movie      & 73.33 & 72.78 & 73.02 & 71.11 & 66.67 \\
& retail     & 66.67 & 69.39 & 66.23 & 62.28 & 52.63 \\
& software   & 86.11 & 83.89 & 83.27 & 76.33 & 53.30 \\
& sport      & 73.86 & 74.24 & 72.38 & 64.77 & 40.91 \\
& university & 97.22 & 94.44 & 94.17 & 91.67 & 83.33 \\
\bottomrule
\end{tabular}%
}
\end{table}

\section{Complete End-to-End Results}
\label{app:full-results}

Table~\ref{tab:main_results_full} extends
Table~\ref{tab:main_results} with Jaccard similarity
and the retrieval paradigm of each method.

\begin{table*}[t]
  \centering
  \caption{Complete end-to-end retrieval results, including Jaccard
  similarity. Best and second-best results are \textbf{bold} and
  \underline{underlined}, respectively. Table-discovery baselines use
  adapted natural-language, file-level retrieval interfaces.}
  \label{tab:main_results_full}
  \scriptsize
  \renewcommand{\arraystretch}{1.0}

  \begin{tabular*}{\textwidth}{
      @{\extracolsep{\fill}} l l c c c c c @{}}
    \toprule
    \multirow{2}{*}{\textbf{Method}}
    & \multirow{2}{*}{\textbf{Paradigm}}
    & \multicolumn{4}{c}{\textbf{Soft Retrieval Metrics}}
    & \multicolumn{1}{c}{\textbf{Strict Metric}} \\
    \cmidrule(lr){3-6}
    \cmidrule(l){7-7}
    &
    & \textbf{Precision}
    & \textbf{Recall}
    & \textbf{F1-score}
    & \textbf{Jaccard}
    & \textbf{Exact Match (EM)} \\
    \midrule

    \rowcolor{gray!15}
    \multicolumn{7}{c}{\textbf{KramaBench}} \\
    \midrule

    BM25 & Flat lexical
    & 39.49\% & 31.44\% & 33.75\% & 24.37\% & 9.41\% \\

    Dense Embedding & Flat semantic
    & 30.19\% & 59.99\% & 37.01\% & 25.01\% & 6.11\% \\

    RAPTOR & Generic tree
    & 32.30\% & 28.07\% & 29.09\% & 26.84\% & 20.55\% \\

    HippoRAG2 & Generic graph
    & \underline{61.27\%}
    & 51.93\%
    & \underline{53.84\%}
    & \underline{46.41\%}
    & 29.95\% \\

    CRAG & Adaptive pipeline
    & 45.49\% & 39.19\% & 41.24\% & 39.19\%
    & \underline{30.65\%} \\

    CoDaKG & Dataset graph + BM25
    & 14.35\% & \textbf{79.57\%}
    & 21.47\% & 13.31\% & 0.00\% \\

    JOSIE & Set-overlap search
    & 16.36\% & 51.02\% & 21.92\% & 14.47\% & 0.00\% \\

    STARMIE & Contrastive table embeddings
    & 13.15\% & 38.72\% & 17.03\% & 10.74\% & 0.00\% \\

    HyperJoin & Hypergraph-based search
    & 15.86\% & 55.74\% & 21.80\% & 13.69\% & 0.00\% \\

    ConnectionLens & Heterogeneous graph
    & 15.00\% & 13.33\% & 13.89\% & 13.33\% & 11.67\% \\

    \rowcolor{blue!5}
    \textbf{\sysname{} (Ours)}
    & \textbf{Query-adaptive graph}
    & \textbf{85.84\%}
    & \underline{76.88\%}
    & \textbf{79.52\%}
    & \textbf{73.33\%}
    & \textbf{56.34\%} \\

    \midrule
    \rowcolor{gray!15}
    \multicolumn{7}{c}{\textbf{BIRD-A}} \\
    \midrule

    BM25 & Flat lexical
    & 32.06\% & 19.01\% & 23.05\% & 17.48\% & 2.98\% \\

    Dense Embedding & Flat semantic
    & 25.74\% & 42.28\% & 28.72\% & 19.19\% & 0.76\% \\

    RAPTOR & Generic tree
    & 43.62\% & 40.14\% & 40.53\% & 31.68\% & 9.50\% \\

    HippoRAG2 & Generic graph
    & \underline{57.15\%}
    & 57.62\%
    & \underline{56.06\%}
    & \underline{48.96\%}
    & 31.61\% \\

    CRAG & Adaptive pipeline
    & 52.41\% & 45.65\% & 47.38\% & 43.99\%
    & \underline{33.41\%} \\

    CoDaKG & Dataset graph + BM25
    & 35.18\% & \textbf{98.76\%}
    & 48.22\% & 35.17\% & 3.19\% \\

    JOSIE & Set-overlap search
    & 38.71\% & 84.93\% & 50.94\% & 37.71\% & 3.19\% \\

    STARMIE & Contrastive table embeddings
    & 34.19\% & 82.98\% & 46.05\% & 33.96\% & 3.19\% \\

    HyperJoin & Hypergraph-based search
    & 36.10\% & \underline{89.98\%}
    & 49.06\% & 35.88\% & 3.19\% \\

    ConnectionLens & Heterogeneous graph
    & 6.25\% & 2.78\% & 3.82\% & 2.78\% & 0.00\% \\

    \rowcolor{blue!5}
    \textbf{\sysname{} (Ours)}
    & \textbf{Query-adaptive graph}
    & \textbf{79.43\%}
    & 79.84\%
    & \textbf{78.38\%}
    & \textbf{73.15\%}
    & \textbf{57.05\%} \\

    \midrule
    \rowcolor{gray!15}
    \multicolumn{7}{c}{\textbf{ACORDAR-D}} \\
    \midrule

    BM25 & Flat lexical
    & 28.63\% & 9.44\% & 11.85\% & 7.90\% & 0.98\% \\

    Dense Embedding & Flat semantic
    & \underline{30.26\%}
    & 9.49\%
    & \underline{12.53\%}
    & 8.55\%
    & 0.20\% \\

    RAPTOR & Generic tree
    & 2.38\% & 9.50\% & 3.81\% & 2.11\% & 0.20\% \\

    HippoRAG2 & Generic graph
    & 25.98\% & 7.10\% & 9.67\% & 6.79\% & 0.24\% \\

    CRAG & Adaptive pipeline
    & 29.07\% & 9.33\% & 12.40\%
    & \underline{9.33\%}
    & \underline{1.18\%} \\

    CoDaKG & Dataset graph + BM25
    & 8.61\% & \textbf{16.67\%}
    & 9.90\% & 5.75\% & 0.00\% \\

    JOSIE & Set-overlap search
    & 6.16\% & 5.95\% & 5.19\% & 3.00\% & 0.00\% \\

    STARMIE & Contrastive table embeddings
    & 8.80\% & 8.94\% & 7.30\% & 4.18\% & 0.00\% \\

    HyperJoin & Hypergraph-based search
    & 7.43\% & 8.15\% & 6.52\% & 3.71\% & 0.00\% \\

    ConnectionLens & Heterogeneous graph
    & 0.00\% & 0.00\% & 0.00\% & 0.00\% & 0.00\% \\

    \rowcolor{blue!5}
    \textbf{\sysname{} (Ours)}
    & \textbf{Query-adaptive graph}
    & \textbf{30.58\%}
    & \underline{13.70\%}
    & \textbf{14.89\%}
    & \textbf{10.24\%}
    & \textbf{1.58\%} \\

    \midrule
    \rowcolor{gray!15}
    \multicolumn{7}{c}{\textbf{SANTOS-A}} \\
    \midrule

    BM25 & Flat lexical
    & 66.43\% & 36.18\% & 42.90\% & 34.45\% & 5.00\% \\

    Dense Embedding & Flat semantic
    & 68.75\%
    & 83.09\%
    & \underline{69.81\%}
    & \underline{59.06\%}
    & 10.00\% \\

    RAPTOR & Generic tree
    & 81.67\% & 31.99\% & 44.34\% & 31.71\% & 0.00\% \\

    HippoRAG2 & Generic graph
    & \textbf{100.00\%}
    & 40.07\% & 56.81\% & 40.07\% & 0.00\% \\

    CRAG & Adaptive pipeline
    & 80.00\% & 58.13\% & 65.99\% & 58.13\% & 5.00\% \\

    CoDaKG & Dataset graph + BM25
    & 49.75\% & 77.83\% & 59.74\% & 45.60\% & 0.00\% \\

    JOSIE & Set-overlap search
    & 27.27\% & 41.08\% & 30.31\% & 27.19\% & \underline{15.00\%} \\

    STARMIE & Contrastive table embeddings
    & 2.40\% & \textbf{100.00\%} & 4.68\% & 2.40\% & 0.00\% \\

    HyperJoin & Hypergraph-based search
    & 22.59\% & 40.00\% & 26.10\% & 22.59\% & \underline{15.00\%} \\

    ConnectionLens & Heterogeneous graph
    & 0.00\% & 0.00\% & 0.00\% & 0.00\% & 0.00\% \\

    \rowcolor{blue!5}
    \textbf{\sysname{} (Ours)}
    & \textbf{Query-adaptive graph}
    & \underline{97.61\%}
    & \underline{99.03\%}
    & \textbf{97.89\%}
    & \textbf{96.64\%}
    & \textbf{90.00\%} \\

    \midrule
    \rowcolor{gray!15}
    \multicolumn{7}{c}{\textbf{WikiJoin-A}} \\
    \midrule

    BM25 & Flat lexical
    & 53.55\% & 53.90\% & 50.20\% & 37.73\% & 5.00\% \\

    Dense Embedding & Flat semantic
    & 39.22\% & 69.85\% & 42.69\% & 28.56\% & 0.00\% \\

    RAPTOR & Generic tree
    & 7.50\% & 0.91\% & 1.62\% & 0.91\% & 0.00\% \\

    HippoRAG2 & Generic graph
    & 91.00\%
    & 55.53\%
    & 65.07\%
    & 53.11\%
    & 20.00\% \\

    CRAG & Adaptive pipeline
    & \underline{91.07\%}
    & 84.99\%
    & \underline{85.74\%}
    & \underline{77.97\%}
    & \underline{40.00\%} \\

    CoDaKG & Dataset graph + BM25
    & 24.50\%
    & \underline{88.22\%}
    & 34.19\% & 21.54\% & 0.00\% \\

    JOSIE & Set-overlap search
    & 32.88\% & 54.44\% & 34.75\% & 24.56\% & 0.00\% \\

    STARMIE & Contrastive table embeddings
    & 1.50\% & 7.50\% & 2.50\% & 1.45\% & 0.00\% \\

    HyperJoin & Hypergraph-based search
    & 25.50\% & 42.59\% & 26.32\% & 16.59\% & 0.00\% \\
    ConnectionLens & Heterogeneous graph
    & 3.57\% & 2.50\% & 2.94\% & 2.08\% & 0.00\% \\

    \rowcolor{blue!5}
    \textbf{\sysname{} (Ours)}
    & \textbf{Query-adaptive graph}
    & \textbf{91.92\%} & \textbf{95.57\%} & \textbf{93.08\%} & \textbf{89.16\%} & \textbf{65.00\%} \\
    \bottomrule
    
  \end{tabular*}

\end{table*}


\section{Sensitivity to Teleportation Probability}
\label{app:alpha_sensitivity}

\begin{figure}[!htbp]
    \centering
    \includegraphics[width=\linewidth]{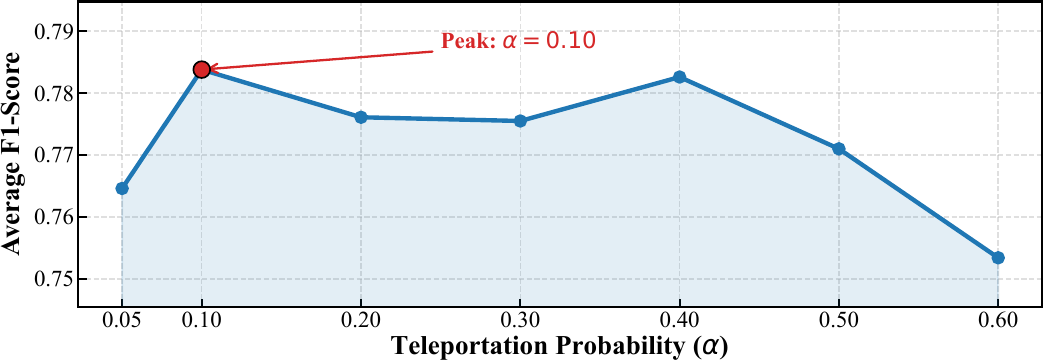}
    \caption{Sensitivity to the teleportation probability
    $\alpha$ on BIRD-A, with all other parameters fixed.}
    \label{fig:alpha_sensitivity}
\end{figure}

Figure~\ref{fig:alpha_sensitivity} reports the effect of
the teleportation probability $\alpha$ on BIRD-A, with
all other parameters fixed. As $\alpha$ varies from
0.05 to 0.60, F1 ranges from 75.34\% to 78.38\%,
with the highest value achieved at $\alpha=0.10$.
We therefore use $\alpha=0.10$ in all experiments.

\end{document}